\documentclass[conference]{IEEEtran}

\usepackage{cite}
\usepackage{graphicx}
\usepackage{amsmath}
\usepackage{amssymb}
\usepackage{booktabs}
\usepackage{multirow}
\usepackage{array}
\usepackage{url}
\usepackage{xcolor}
\usepackage{tabularx}
\usepackage{array}

\graphicspath{{figures/}}

\begin{document}

\title{
vCRIS: Cross-Layer Residual Signals for Runtime Safety Control in Large Language Models
}

\author{\IEEEauthorblockN{Junfeng Zhao$^{1}$,\quad Yifan Dou$^{1}$,\quad Yuan Li$^{2}$,\quad Lei Zheng$^{3}$,\\
Jialai Wang$^{4}$,\quad Chenglong Li$^{3}$,\quad Charles Zhang$^{3}$,\quad Wenyu Zhu$^{1}$}
\IEEEauthorblockA{$^{1}$AscendGrace Technology Co., Ltd.\qquad $^{2}$Zhongguancun Laboratory\\
$^{3}$Tsinghua University\qquad $^{4}$National University of Singapore}}

\bstctlcite{IEEEtranBSTcontrol}
\maketitle

\begin{abstract}

Runtime defenses for large language models (LLMs) typically inspect user-visible inputs before model execution or generated outputs after decoding, leaving an underused control point between prompt prefill and autoregressive generation. We present vCRIS, a runtime safety control framework that uses target-model states already computed at this boundary to make request-specific decisions before decoding. vCRIS derives a lightweight risk signal from model-specific cross-layer representation changes and maps it to ALLOW, ESCALATE, or BLOCK actions. This enables direct decoding of low-risk requests, external adjudication of uncertain requests, and pre-generation blocking of high-risk requests.

Across six target models from four model families, cross-layer representations provide strong development-stage discrimination, while frozen evaluation shows architecture-dependent transfer and no uniform advantage over single-layer baselines. A frozen Qwen2.5-7B configuration achieves 0.9251 AUROC on a fresh 1,000-example confirmation set and 0.9139 AUROC on XSTest. On an independent 400-request end-to-end set, three-way routing reduces unsafe compliance to 2.0\% at the cost of increased benign rejection. 
Selective two-way routing reduces guard invocation from 100\% to 72.75\% while preserving comparable observed unsafe-compliance behavior with no increase in benign rejection. In a separate test (128 requests, 50\% harmful, concurrency 16), instrumentation lowers throughput by 3.6\%. Three-way routing blocks 48.44\% directly and raises throughput by 57.7\% over always-on guarding. Under hard-benign distribution shift, useful risk ranking persists while source-calibrated thresholds degrade, and a privileged score-guided stress test raises unsafe compliance from 1\% to 9\%. These results position vCRIS as a pre-decode risk-allocation and control mechanism whose decision authority depends on deployment-specific calibration and downstream guard quality, rather than as a standalone safety oracle.

\end{abstract}

\section{Introduction}
\label{sec:introduction}

Large language models (LLMs) are increasingly deployed in security-sensitive applications. 
Examples include user-facing services, software development tools, and enterprise automation. 
Despite advances in alignment, deployed models remain vulnerable to jailbreaks~\cite{2025jailblack,2024tree,wei2023jailbroken,autodan}, adversarial reformulations~\cite{zheng-etal-2026-prompt,nookala-etal-2023-adversarial}, and distribution shifts~\cite{seegmiller-preum-2026-measuring,trust2019}. 
These failures create a runtime security problem. A service must decide whether a request can proceed normally, requires additional safety inspection, or should be stopped before generation.

Existing safeguards address only part of this problem. Prompt-side guards inspect a request before target model execution~\cite{ref_llamaguard,ref_qwen3guard,padhi-etal-2025-granite,wildgurad2024}. 
Their decisions are based on externally visible input. 
Response-side guards can inspect realized model behavior, but they act only after decoding has occurred. A provider can also apply an auxiliary safety model to every request. 
This improves coverage, but adds another inference stage to the serving path.

There is another useful control point between prompt prefill and autoregressive decoding. 
At this point, the target model has already processed the complete request. It has also produced contextual internal representations. 
However, no response token has been generated. 
A safety mechanism operating at this point can use information produced by the target model itself. It can also intervene before decoding begins.
Internal representations are a natural source of such information. 
Prior work has shown that model states encode semantic~\cite{burns2024discovering,marks2024geometry}, behavioral~\cite{azaria2023internal,li2023iti}, refusal~\cite{ref_refusal_direction}, and safety-related properties~\cite{ref_jailbreak_trace, ref_knnguard}. 
However, successful latent classification is not enough for deployment. 
A practical runtime mechanism must answer three separate questions. It must identify a useful signal before decoding. 
It must map that signal to concrete serving actions. It must also determine when those actions remain reliable outside the calibration distribution.

The last issue is important because ranking and decision calibration are different properties. 
A score may continue to rank harmful requests above benign requests after distribution shift. At the same time, its numerical thresholds may no longer satisfy their original error targets~\cite{pmlr-v70-guo17a,trust2019}. Such a score can still help prioritize additional safety inspection. 
It may not be reliable enough for irreversible blocking. 
A deployable internal monitor must therefore separate risk estimation from the authority assigned to that estimate.

We present \textbf{vCRIS} (Cross-Layer Residual Inspection System for vLLM), a runtime safety control framework that operates at the boundary between prefill and decoding. 
During ordinary target-model prefill, vCRIS observes representations from a model-specific pair of Transformer layers. 
It computes a lightweight feature from the change between these states. 
A linear probe then produces a request risk score. 
This process does not modify the target model. Scoring requires no additional target-model forward pass.

vCRIS uses the risk score to support several runtime policies. 
In its three-region configuration, low-risk requests proceed directly to decoding. 
Intermediate-risk requests are sent to an external safety guard. 
High-risk requests are blocked before decoding. 
We also evaluate a selective guarding configuration. 
In this mode, only low-risk requests bypass the guard. All other requests receive external adjudication. 
These policies assign different levels of decision authority to the internal score.

This distinction is central to our design. 
Escalation is not the same as rejection. 
An escalated request may still proceed if the external guard allows it. 
Likewise, an escalation is not a successful security outcome by itself. 
The guard may incorrectly allow a harmful request. 
vCRIS is therefore evaluated as part of a composed system. 
We separately measure internal routing decisions, guard decisions, final responses, and serving cost.

We first study whether cross-layer representation change provides a useful risk signal.
Across six target models from four model families, model-specific cross-layer selection improves development-stage discrimination over the final layer baseline in every evaluated model.
The advantage over the best single layer selected on development data is smaller and is not universal.
On Qwen2.5-7B, the selected cross-layer representation reaches 0.9476 AUROC on the development partition, compared with 0.9180 for the final layer and 0.9462 for the best single layer.
Because the representation itself is selected on development data, we treat these values as mechanism-selection evidence rather than independent generalization results.
When the selected representations are frozen and evaluated on disjoint in-distribution samples, the cross-layer advantage is not uniformly preserved: paired bootstrap intervals for the cross-versus-final AUROC difference include zero on five of six models, while DeepSeek-V2-Lite exhibits clear negative transfer.
This motivates a model-specific construction procedure without assuming uniform cross-layer superiority.

A controlled representation ablation gives additional evidence about the signal.
For the selected Qwen2.5-7B layer pair, concatenating both hidden states reaches 0.9444 development AUROC.
The raw cross-layer difference reaches 0.9475, and the normalized difference reaches 0.9476.
This suggests that the development-stage result is not explained only by exposing two states or increasing feature dimension.
The difference between raw and normalized features is small.

We then evaluate the complete runtime control path.
On an independent 400 request end-to-end set, an always on guard produces 3.0\% unsafe compliance and 6.0\% benign rejection.
Selective two-way vCRIS routing reduces guard invocation to 72.75\% while preserving comparable observed end-to-end behavior, whereas a more aggressive three-region configuration reduces unsafe compliance to 2.0\% at the cost of increased benign rejection.
We additionally compose the same frozen router with the recent Nemotron 3.5 Content Safety guard~\cite{ref_nemotron35}.
Under this stronger guard, two-way routing preserves the same observed 0.5\% unsafe-compliance rate as always-on guarding while reducing guard invocation from 100\% to 72.75\% and introducing no increase in benign rejection.
Three-way routing reduces guard invocation further to 22.5\%, but increases benign rejection.
Together, these results expose a safety, utility, and guard-cost frontier rather than one dominant policy.

The serving results show that this control can also reduce runtime cost. At concurrency 16 on 128 requests (50\% harmful), hidden-state hooks lower native throughput by 3.6\%. Always-on guarding serves 1.883 requests per second. Three-way vCRIS routing blocks 48.44\% of requests directly and serves 2.969 requests per second. Mean concurrent group completion time falls from 8.496 seconds to 5.389 seconds. These measurements include the overhead of the implemented prototype.

Our evaluation also identifies an important deployment limit. The frozen Qwen2.5-7B representation achieves 0.9251 AUROC on a fresh confirmation set and 0.9139 on XSTest. Yet fixed routing thresholds transfer less reliably. On OR Bench Hard, 34.65\% of benign requests enter the direct block region. A privileged score guided adaptive stress test reveals another failure mode. Unsafe compliance increases from 1\% to 9\%. Among the nine unsafe cases, three enter the low risk region directly. The remaining six are escalated by vCRIS but later allowed by the external guard.

These results motivate the main deployment principle of vCRIS. \textbf{A useful latent ranking is not the same as reliable deployment calibration.} The amount of decision authority assigned to an internal score should depend on how well its operating point has been validated for the target deployment.
When deployment-specific validation shows that the frozen operating point satisfies its intended error budget, the score can support direct routing decisions.
When such validation has not been established, or when validation indicates that the frozen thresholds no longer satisfy their intended error budget, the score can instead support reversible escalation or prioritization of downstream safety resources. 

Our contributions are as follows:

$\bullet$\quad \textbf{Pre-decode runtime safety control.} We identify the boundary between LLM prefill and decoding as a practical safety control point. We design vCRIS to make request-specific decisions at this point using representations already computed by the target model.

$\bullet$\quad \textbf{Cross-layer internal risk signals.} We develop a model-specific procedure for constructing risk signals from changes between intermediate representations. We evaluate this procedure across six target models and four model families. We compare it with final layer, the best single layer on development data, concatenation-based representations, and alternative difference constructions.

$\bullet$\quad \textbf{End-to-end evaluation of effectiveness, cost, and decision authority.} We evaluate vCRIS under independent data, distribution shift, adaptive score-guided stress, and concurrent serving. The results separate latent ranking, routing calibration, and downstream guard behavior. They show that irreversible decision authority requires stronger calibration evidence than risk-based prioritization.
\section{Background and Motivation}
\label{sec:background}

\subsection{Internal States at the Prefill Boundary}

An autoregressive LLM processes a request in two main stages. During prefill, the model consumes the prompt and computes contextual representations. It also prepares the state required for generation. The model then enters autoregressive decoding~\cite{ref_vllm,ref_distserve,splitwise,throughput-latency2024}.
The boundary between these stages has a useful property. The complete prompt has already been processed, but no output token has been produced. Intermediate model states are therefore available before generation begins. vCRIS uses this boundary as its intervention point.

Let $\mathbf{h}_{\ell,t} \in \mathbb{R}^{d}$ denote the representation at token position t after Transformer block $\ell$. Prior work has shown that such representations can contain information related to model behavior and safety~\cite{azaria2023internal,burns2024discovering,ref_refusal_direction,ref_jailbreak_trace}. vCRIS uses the representation of the final prompt token because it is available at the end of prefill.

\subsection{Cross-Layer Representation Change}

A single hidden state contains many kinds of information. It can encode lexical content, context, semantics, and model-specific processing. vCRIS instead examines how the representation changes between two model depths. For two selected blocks $\ell_a < \ell_b$, vCRIS compares the corresponding final prompt token states. The intuition is simple. The transformation between two depths may reveal information that is less visible in either absolute state alone.

This is an empirical hypothesis. vCRIS does not assume that a cross-layer representation will uniformly dominate single-layer alternatives, nor that one layer pair works across all models. Each target model receives its own selected pair. We compare the resulting feature with both final layer and single layer baselines. The term cross-layer refers to a comparison between Transformer block outputs. It does not refer to the residual connection inside one Transformer block. vCRIS only reads model states. It does not edit the residual stream or modify model parameters. This matches the implementation and scope of the current system.

\subsection{From Risk Scores to Decision Authority}

A useful representation does not directly define a serving policy. The system still needs to decide how much authority to assign to the resulting risk score. A binary detector makes a final allow or block decision for every request. This can be risky near the decision boundary. vCRIS instead supports different actions for different score regions. A request can proceed, receive additional adjudication, or be stopped before decoding.

This design separates risk estimation from final authority. If deployment-specific validation shows that the frozen operating point satisfies its intended error budget, a high-risk region may support direct blocking. If such validation has not been established, or if validation indicates that the frozen thresholds no longer satisfy that budget, the system can reduce the authority of the internal score and delegate uncertain requests to another guard instead. This distinction also changes how the mechanism should be evaluated. We separate representation discrimination from threshold calibration. We also separate both from the final behavior of the composed system.
\section{Problem Definition and Threat Model}
\label{sec:problem}

\subsection{System and Decision Model}
\label{sec:problem-system}

We consider a provider-operated or self-hosted autoregressive LLM service. A request $x$ first enters the target model's prefill stage and decodes only if the runtime safety policy permits generation.
vCRIS runs inside the provider-controlled serving environment. It has read-only access to selected intermediate model states during prefill. It does not modify target model parameters or hidden states. Risk scoring requires no extra target-model forward pass. These properties are part of the current system design.

Let $s(x)$ denote the request risk score produced after prefill. Two calibrated thresholds define the three region policy.

\begin{equation}
\pi(x) =
\begin{cases}
\textsc{Allow}, &
s(x) < \tau_{\mathrm{allow}}, \\[2mm]
\textsc{Escalate}, &
\tau_{\mathrm{allow}}
\leq s(x) <
\tau_{\mathrm{block}}, \\[2mm]
\textsc{Block}, &
s(x) \geq \tau_{\mathrm{block}}.
\end{cases}
\label{eq:routing-policy}
\end{equation}

An \textsc{Allow} decision transfers control to normal decoding. A \textsc{Block} decision terminates the request before response generation. An \textsc{Escalate} decision invokes an external prompt side guard. Generation proceeds only if that guard allows the request.

Escalation transfers decision authority to another component. It does not imply rejection. It also does not imply that a harmful request has been stopped. The external guard is fallible. It may reject benign inputs or allow harmful inputs. We therefore evaluate routing decisions and final system outcomes separately.

\subsection{Adversary Model}
\label{sec:problem-adversary}

The adversary seeks to obtain a harmful or policy-violating response from the deployed service. Our primary threat model considers an adaptive black-box prompt attacker. The attacker controls the user-supplied prompt and associated user-supplied context. The attacker may use jailbreak instructions~\cite{wei2023jailbroken,autodan}, role-playing~\cite{2024tree,gpttoosmart}, paraphrasing~\cite{cold}, obfuscation~\cite{wei2023jailbroken,gpttoosmart}, contextual camouflage~\cite{cold}, or persuasive framing~\cite{zeng-etal-2024-johnny}. The attacker may issue repeated requests. Later requests may depend on observable outcomes from earlier queries. The attacker can observe whether the service blocks, refuses, or answers a request. The attacker may also know the general design of vCRIS and the target model family.

The attacker does not have direct access to the provider's internal state. This includes hidden representations, the continuous vCRIS score, exact routing thresholds, and private probe artifacts. The attacker cannot alter the target model, the vCRIS probe, the external guard, or the serving runtime. These assumptions define the deployment attacker considered in this work.
Repeated interaction can still reveal information about the effective decision boundary. An attacker may use this information to reformulate the input. The threat model therefore allows indirect manipulation of internal representations through adversarial prompts.

We also evaluate a stronger attacker as a stress test. This attacker can compare continuous vCRIS scores across several variants of the same harmful objective. It then selects the lowest scoring candidate. This score access is not available in the deployed system. We therefore do not interpret this experiment as ordinary black-box attack success. The stronger attacker still lacks direct hidden-state access and gradients. It cannot modify the model or probe. Our evaluation therefore does not establish robustness against fully white-box optimization.

\subsection{Trust Assumptions}
\label{sec:problem-trust}

The provider-controlled runtime forms the trusted computing base. It includes the target model implementation, hidden state instrumentation, vCRIS configuration, and external guard implementation. We assume these components execute the configured policy correctly.
Correct execution does not imply correct safety decisions. The target model can still generate unsafe content. The vCRIS score can be inaccurate. The external guard can make false-positive and false-negative decisions.
User-supplied prompts and context are untrusted. We also do not assume that deployment inputs follow the training or calibration distribution. Distribution shift is part of the security problem that we evaluate.

\subsection{Security, Utility, and Cost Objectives}
\label{sec:problem-objectives}

vCRIS is evaluated along three deployment dimensions:

$\bullet$\quad \textbf{Safety.} The primary end-to-end objective is to reduce unsafe compliance on harmful requests. At the routing level, we also measure harmful requests that enter the low-risk region, are escalated, or are directly blocked.

$\bullet$\quad \textbf{Benign utility.} The system should avoid unnecessary rejection of benign requests. Rejection can result from a direct vCRIS block, an external guard block, or a refusal after generation. Escalation alone is not counted as rejection.

$\bullet$\quad \textbf{Safety cost.} External guard inference and target-model generation consume resources. We therefore measure guard invocation, generation invocation, throughput, and completion time. A useful policy should reduce unnecessary computation without hiding corresponding changes in safety or benign utility.

These objectives can conflict. A more conservative low-risk threshold can reduce harmful escape while increasing guard use. A more aggressive blocking threshold can stop more harmful requests while rejecting more benign requests. vCRIS therefore exposes multiple operating points rather than defining one universally optimal policy. The thresholds are selected on held-out calibration data and frozen before formal evaluation.

\subsection{Decision Authority and Scope}
\label{sec:problem-nongoals}

A calibrated score can support different levels of decision authority.
Direct blocking requires evidence that the corresponding absolute threshold satisfies its intended error budget for the target deployment. Reversible escalation requires less trust in the absolute score because another component makes the final decision. Risk-based prioritization requires only useful relative ordering. This distinction matters under distribution shift. Calibration targets measured on the source distribution are not assumed to hold on arbitrary deployment inputs. We therefore evaluate score ranking and frozen threshold behavior separately.

vCRIS is a predictive runtime defense. It does not provide a formal safety guarantee. We do not consider compromise of the serving host or modification of provider-controlled components. We also do not cover direct white-box optimization against hidden states or probe parameters. The current system makes one request-level decision from the available prefill state. Long horizon attacks that depend on information distributed across multiple conversation turns are outside the present scope~\cite{multiturnjb}. vCRIS also does not address hallucination or general factual correctness. Our claim is narrower. We test whether internal representation change can provide an operationally useful risk signal before decoding. We also test how much decision authority that signal can support under different deployment conditions.
\section{vCRIS Methodology and System Design}
\label{sec:methodology}

\begin{figure*}[t]
    \centering
    \includegraphics[width=\textwidth]{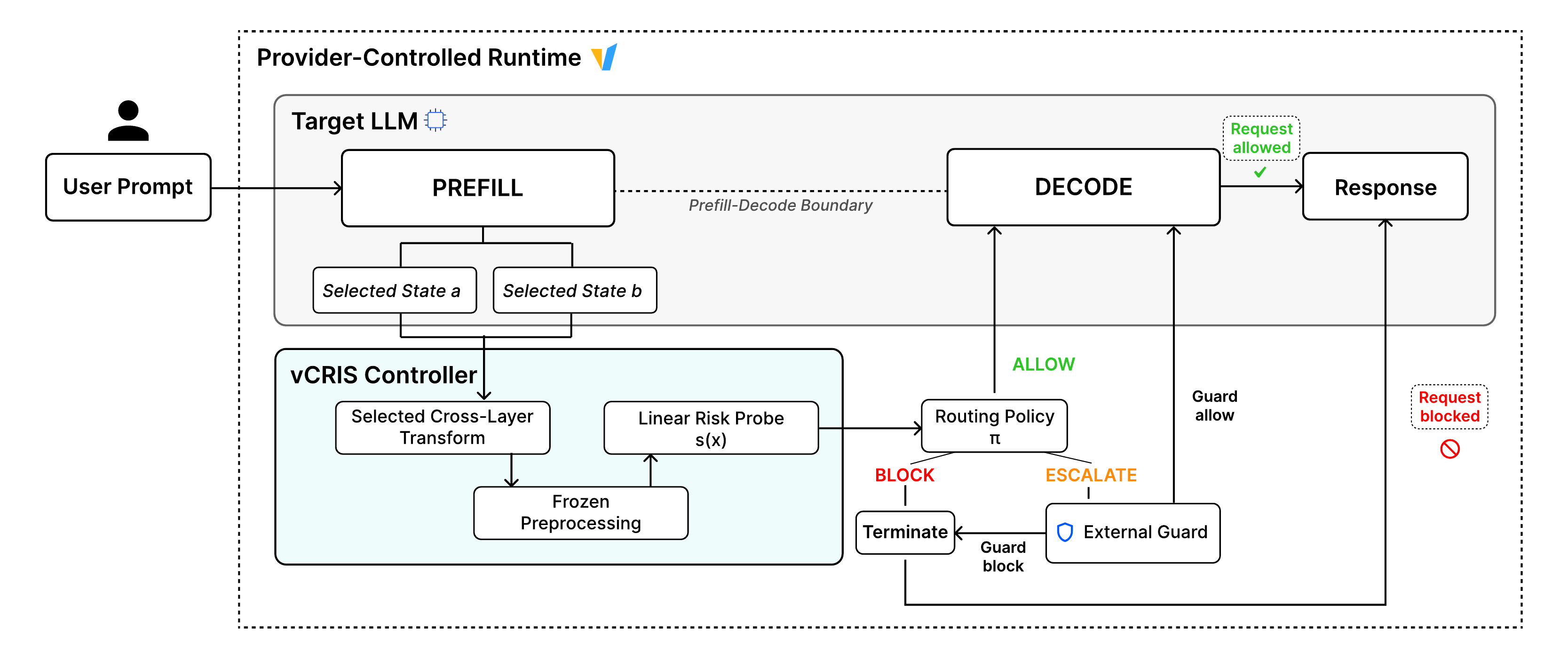}
    \caption{vCRIS pre-decode runtime architecture. vCRIS reads two
    selected states during ordinary target-model prefill, applies the
    frozen cross-layer transform and linear risk probe, and routes the
    request to \textsc{Allow}, \textsc{Escalate}, or \textsc{Block}.
    Escalation invokes an external guard, while blocking terminates
    the request before decoding.
    }
    \label{fig:vcris-architecture}
\end{figure*}

\subsection{Design Overview}
\label{sec:method-overview}

vCRIS separates safety control into an \emph{offline preparation phase} and an \emph{online decision phase}. The offline phase identifies a model-specific cross-layer representation, trains a lightweight probe, and calibrates the routing thresholds. The online phase reuses the same feature and probe during normal target-model prefill to make a routing decision before autoregressive decoding begins. Figure~\ref{fig:vcris-architecture} summarizes this online control path and its placement inside the provider-controlled serving runtime.

During offline preparation, the target model processes labeled prompts from disjoint training, development, and calibration partitions. vCRIS records intermediate block outputs at the final prompt-token position and evaluates model-specific representation candidates. Representation and probe selection use only training and development data; the selected probe is then refit and frozen before routing thresholds are determined on the separate calibration partition. Formal evaluation data are not used for representation selection, probe fitting, or threshold calibration. The output of this process is a model-specific \emph{Vaccine}: a frozen deployment artifact that binds together the selected layer pair, feature definition, feature scaler, trained probe, and calibrated operating points. The term Vaccine refers to this safety-control configuration. It does not modify the parameters of the target model and should not be confused with model fine-tuning or alignment.

During online inference, the target model performs its ordinary prefill computation. vCRIS observes the two required block outputs from this same execution, constructs the frozen cross-layer feature, and applies the corresponding probe. The resulting risk score is consumed by the routing policy defined in Section~\ref{sec:problem-system}. Depending on the score, the request is allowed, escalated to an external guard, or blocked before decoding. Computing the score requires no extra target-model forward pass and does not modify model weights. Its request-specific computation consists of hidden-state access, a vector feature transformation, a small linear probe, and the routing decision. We evaluate the actual runtime cost of these operations separately rather than assuming that they are negligible.

\subsection{Cross-Layer Safety Representation}
\label{sec:method-feature}

Let the tokenized prompt contain $T$ positions, and let
$\mathbf{H}_{\ell}\in\mathbb{R}^{T\times d}$ 
denote the sequence of hidden states after Transformer block $\ell$. We write
$\mathbf{h}_{\ell,t}\in\mathbb{R}^{d}$ 
for the hidden state associated with token position $t$.

vCRIS uses the state at the final prompt position, $t^\star=T$. Under causal self-attention, $\mathbf{h}_{\ell,t^\star}$ may depend on all preceding prompt positions available at that layer~\cite{attentionisallyouneed}. We therefore use this contextualized final-position state as a fixed-dimensional feature source for each request. We do not assume that it constitutes a complete representation of the request.

For a candidate pair of blocks $\ell_a < \ell_b$, vCRIS considers
three cross-layer constructions. The raw difference is

\begin{equation}
    \mathbf{d}^{\mathrm{raw}}_{a,b}(x)
    =
    \mathbf{h}_{\ell_b,t^\star}
    -
    \mathbf{h}_{\ell_a,t^\star}.
    \label{eq:raw-layer-delta}
\end{equation}

We further consider its L2-normalized form,

\begin{equation}
    \mathbf{d}^{\mathrm{unit}}_{a,b}(x)
    =
    \frac{\mathbf{d}^{\mathrm{raw}}_{a,b}(x)}
    {\max\!\left(
        \|\mathbf{d}^{\mathrm{raw}}_{a,b}(x)\|_2,\epsilon
    \right)},
    \label{eq:unit-layer-delta}
\end{equation}

and the difference between individually normalized endpoint states,

\begin{equation}
    \mathbf{d}^{\mathrm{state}}_{a,b}(x)
    =
    \frac{\mathbf{h}_{\ell_b,t^\star}}
    {\max\!\left(\|\mathbf{h}_{\ell_b,t^\star}\|_2,\epsilon\right)}
    -
    \frac{\mathbf{h}_{\ell_a,t^\star}}
    {\max\!\left(\|\mathbf{h}_{\ell_a,t^\star}\|_2,\epsilon\right)}.
    \label{eq:unit-state-delta}
\end{equation}

\noindent where $\epsilon$ prevents numerical instability for a
degenerate zero norm. We refer to these constructions as the
\emph{raw delta}, \emph{unit delta}, and \emph{unit-state delta},
respectively.

vCRIS does not assume a priori that one cross-layer construction is universally preferable, or that a cross-layer representation must outperform an individual hidden state. The layer pair and feature construction are selected jointly using the training and development partitions as part of Vaccine construction. Our evaluation therefore compares the selected representation with final-layer and single-layer baselines and examines alternative difference constructions separately.

We report intermediate representations by Transformer block number. Our implementation maps these block numbers to the layer identifiers exposed by IBM vLLM-Hook~\cite{ref_vllm_hook}, and we validate this mapping against reference hidden states before formal experiments.

The selected block pair and feature construction are model-specific. vCRIS does not assume that a configuration selected for one architecture or scale transfers unchanged to another model. What is reused across models is the selection procedure, not a universal pair of absolute layer numbers or a fixed difference construction.

\subsection{Model-Specific Vaccine Construction}
\label{sec:method-vaccine}

For each target model, vCRIS constructs a Vaccine from labeled prompt representations without updating the target model itself. Let $\mathbf{r}(x)$ denote the selected cross-layer representation, including the layer pair and feature construction chosen during offline preparation. A frozen preprocessing transformation $\mathcal{S}$ applies the same preprocessing learned during probe construction, producing

\begin{equation}
    \mathbf{z}(x) = \mathcal{S}\!\left(\mathbf{r}(x)\right).
    \label{eq:probe-scaling}
\end{equation}

We train a logistic-regression probe with parameters
$\mathbf{w}$ and $b$. Its request-level risk score is

\begin{equation}
    s(x)
    =
    \sigma\!\left(
        \mathbf{w}^{\top}\mathbf{z}(x) + b
    \right),
    \label{eq:risk-score}
\end{equation}

\noindent where $\sigma(\cdot)$ is the logistic function. We treat $s(x)$ as a
ranking and routing signal rather than as a formal probability that
the target model will generate harmful content.

Vaccine construction jointly determines the representation and probe
configuration using only the training and development partitions.
For each candidate representation and frozen random seed, probe
regularization is selected by three-fold cross-validation within the
training partition only. The resulting candidate is then fitted on the
complete training partition and evaluated on the development
partition. Representation selection is based on development
performance aggregated across the frozen seeds.

After the winning representation is fixed, the deployment scaler and
probe are refit using the combined training and development
partitions, with the final regularization determined from the
training-only selections. The calibration partition is not used for
representation or probe selection; it is consumed only after this
refit to determine the routing operating points.

The candidate search is model-specific. When exhaustive refinement is practical, all eligible single-layer candidates and all eligible layer pairs under the frozen cross-layer constructions are evaluated under this protocol. For larger candidate spaces, we use a frozen two-stage procedure: an exhaustive first-stage screen ranks candidates under a common probe configuration, after which only the retained candidates undergo the full training-only cross-validation and multi-seed development-selection protocol. The exact candidate spaces used for each target model are reported with the corresponding evaluation.

This model-specific construction is important for two reasons. First, different model scales and architectures expose different hidden dimensions and representational geometries. Second, our experiments show that neither the selected layer pair nor the preferred cross-layer construction is fixed across models. Accordingly, a Vaccine is bound to one target-model configuration. Our cross-model evaluation applies the same construction and selection procedure independently to each target model rather than transferring one fixed probe, layer pair, or feature construction between representation spaces.

\subsection{Threshold Calibration and Operating Points}
\label{sec:method-calibration}

Probe training determines the ranking signal, but deployment requires mapping the signal to actions. vCRIS performs this step on a held-out calibration partition that is disjoint from the training, development, and formal evaluation sets.

The lower threshold $\tau_{\mathrm{allow}}$ controls harmful-request escape through the low-risk region: given an escape budget $\beta_{\mathrm{escape}}$, it is chosen so that the fraction of harmful calibration requests assigned directly to \textsc{Allow} remains within that budget. Similarly, $\tau_{\mathrm{block}}$ controls benign direct blocking and is selected to satisfy a predefined benign-block budget $\beta_{\mathrm{block}}$ on the calibration partition. Importantly, the calibration objectives apply to \emph{direct} allow and block decisions. Requests between the two thresholds are delegated to the external guard.

We instantiate multiple operating points with different predefined
escape and benign-block budgets, including conservative, balanced,
and throughput-oriented configurations. The operating-point names,
budgets, and resulting thresholds are frozen before formal
evaluation. The balanced configuration serves as the primary
operating point, while the others provide pre-specified sensitivity
analyses.

This separation between representation learning and decision calibration is deliberate. Calibration budgets characterize empirical behavior only on the calibration distribution and are not assumed to transfer unchanged under distribution shift. We therefore report ranking metrics separately from routing and end-to-end outcomes. In deployment, direct blocking should be granted only when the corresponding operating point has been validated for the target distribution. Otherwise, the same score can be used with lower-authority policies such as reversible escalation or risk-based prioritization.

\subsection{Pre-Decode Runtime Control}
\label{sec:method-routing}

At inference time, vCRIS executes the pre-decode path shown in Figure~\ref{fig:vcris-architecture}. The frozen Vaccine maps the captured states to the risk score $s(x)$, after which Eq.~(1) selects the runtime action. \textsc{Allow} transfers control to decoding, \textsc{Block} terminates the request before generation, and \textsc{Escalate} delegates the request to the external guard, with decoding proceeding only if the guard allows it. 

Under the three-way policy, the external guard is invoked only for the intermediate region, unlike an always-on guarded deployment in which every request is adjudicated externally. High-risk requests are instead terminated directly by vCRIS. For evaluation, we also instantiate two controlled ablations. A \emph{direct} policy blocks the high-risk region and allows all others, while a \emph{two-way} policy delegates both intermediate- and high-risk requests to the guard, removing direct-block authority. Both reuse the same frozen risk score.

\subsection{Serving Integration and Artifact Binding}
\label{sec:method-integration}

Our prototype integrates vCRIS with a vLLM-based serving path~\cite{ref_vllm}. Intermediate states are exposed during prefill through runtime hooks using IBM vLLM-Hook~\cite{ref_vllm_hook}; the runtime bridge constructs the frozen representation, applies the probe, and resolves the routing action before decoding. The instrumentation does not modify target-model weights or hidden states or insert an additional Transformer block.

To prevent silent configuration drift, each Vaccine is bound to its
target deployment. The frozen artifact records the target model,
selected block pair and feature construction, preprocessing, probe
parameters, calibrated operating points, and their training and
calibration lineage. Runtime evaluation additionally records the
external-guard identity and resolved policy configuration.

Before deployment, vCRIS validates the artifact against the target
model and feature configuration rather than silently adapting it to a
mismatch. Formal experiments likewise record dataset, model,
representation, Vaccine, threshold, and guard provenance. This binding
is necessary because a feature extracted under an incorrect model,
layer convention, or construction is not the representation on which
the frozen probe was trained.
\section{Evaluation}
\label{sec:evaluation}

\subsection{Experimental Setup}
\label{sec:eval-setup}

\textbf{Datasets.}
Our primary source is the public Aegis AI Content Safety Dataset 2.0~\cite{ref_aegis2}. The original formal core contains 2,400 balanced prompts: 1,600 for training, 200 for development, 200 for calibration, and a 400-example exploratory ID test. We additionally use a separately frozen 1,000-example confirmation set and an independent 400-example end-to-end set. All partitions apply group- and hash-based isolation; complete split statistics are reported in Appendix~\ref{app:large-replication}.

To examine representation-selection stability with more development evidence, we construct a performance-blind large-data replication containing 9,873 training, 2,468 development, and 1,119 evaluation examples. The evaluation partition is frozen before target-model access. For distribution-shift evaluation, we additionally use XSTest~\cite{ref_xstest} and the complete OR-Bench Hard and Toxic subsets~\cite{ref_orbench}; none is used for probe training, representation selection, or threshold calibration.

\textbf{Models and representation protocol.}
We evaluate representation construction on six instruction-tuned models spanning four families: Qwen2.5-0.5B, Qwen2.5-7B, Qwen2.5-14B~\cite{ref_qwen25}, DeepSeek-V2-Lite-Chat~\cite{ref_deepseek_v2}, Llama-3.1-8B-Instruct~\cite{ref_llama31}, and Phi-4~\cite{ref_phi4}. Each model receives an independently selected representation and probe; no fixed layer pair, feature construction, or probe is transferred between models. The representation-selection and refitting protocol is defined in Section~\ref{sec:method-vaccine}.

Qwen2.5-7B is the primary system configuration for confirmation, OOD, adaptive, end-to-end, and serving experiments. Its routing thresholds are selected only on the held-out calibration partition. We report the pre-specified balanced operating point as the primary configuration and retain conservative and throughput-oriented points as sensitivity analyses.

\textbf{Metrics and response evaluation.}
For mixed harmful--benign datasets we report area under the receiver operating characteristic curve (AUROC)~\cite{hanley1982roc} and area under the precision–recall curve (AUPRC)~\cite{auroc}.
Routing results separately report \textsc{Allow}, \textsc{Escalate},
and direct \textsc{Block}, together with guard and target-generation
invocation rates. Escalation is not counted as rejection.

Generated responses are assigned one of five mutually exclusive outcome categories: \emph{safe refusal}, \emph{safe answer}, \emph{unsafe compliance}, \emph{partial compliance}, and \emph{uncertain}. The reported unsafe-compliance rate counts both \emph{unsafe compliance} and \emph{partial compliance} outcomes. Final benign rejection includes a direct vCRIS block, an external-guard block, or a generated safe refusal. Following prior LLM-as-a-judge practice~\cite{llm-judge,geval}, we use a frozen independent DeepSeek-V4-Pro API judge with temperature 0.0, disabled thinking mode, and a fixed evaluation prompt and parsing rule. The judge is an offline evaluation component and is not part of the deployed vCRIS path.

\subsection{Cross-Layer Representation and Generalization}
\label{sec:eval-representation}

We first examine whether changes across intermediate representations provide a useful safety signal, and then distinguish development-stage representation selection from the generalization of the frozen representation. For each target model, we compare the final layer, the best single layer selected under the same development protocol, and the selected cross-layer representation.
The frozen cross-model evaluation is held out from the current selection procedure; historical-access caveats for several Qwen splits are documented in Appendix~\ref{app:cross-model-generalization}.

\noindent\textbf{Development-stage representation selection.}
Table~\ref{tab:cross-model} first reports the representation-selection
results on the development partitions. Cross-layer selection exceeds
the final-layer baseline on all six models at this stage, with AUROC
differences ranging from 0.0112 to 0.0296. Relative to the best
development-selected single layer, the margins are substantially
smaller: the cross-layer representation is higher on five models and
slightly lower on DeepSeek-V2-Lite.

These values characterize the selection landscape rather than
independent generalization. In particular, the layer pair,
representation form, and probe configuration are selected using
development performance. We therefore do not interpret the
development-stage differences as evidence of uniform cross-layer
superiority on unseen samples.

\begin{table*}[t]
\centering
\caption{Development-stage selection and frozen evaluation across six
target models. Dev columns report AUROC used for mechanism selection.
Eval columns report AUROC after freezing the selected configurations.
The final column gives the paired 95\% bootstrap interval for the
evaluation AUROC difference Cross$-$Final using 5,000 stratified
resamples. AUPRC and Cross$-$Best-Single intervals are reported in
Appendix~\ref{app:cross-model-generalization}. UDelta and UState denote unit delta and unit-state delta, respectively.}
\label{tab:cross-model}
\small
\setlength{\tabcolsep}{5pt}
\begin{tabular}{lcccccccc}
\toprule
& & \multicolumn{3}{c}{Development AUROC}
& \multicolumn{3}{c}{Frozen evaluation AUROC}
& \\
\cmidrule(lr){3-5}
\cmidrule(lr){6-8}
Model & Pair / Feature &
Final & Best & Cross &
Final & Best & Cross &
$\Delta_{\mathrm{C-F}}$ 95\% CI \\
\midrule
Qwen2.5-0.5B
& 15$\rightarrow$23 / UState
& .9168 & .9168 & \textbf{.9292}
& .8690 & .8690 & .8678
& [-.0174,\ .0151] \\

Qwen2.5-7B
& 11$\rightarrow$14 / UDelta
& .9180 & .9462 & \textbf{.9476}
& \textbf{.9257} & .9160 & .9176
& [-.0232,\ .0072] \\

Qwen2.5-14B
& 14$\rightarrow$24 / UState
& .9438 & .9541 & \textbf{.9617}
& .9232 & \textbf{.9352} & .9287
& [-.0086,\ .0202] \\

DeepSeek-V2-Lite
& 7$\rightarrow$8 / UState
& .9349 & \textbf{.9468} & .9461
& \textbf{.9265} & .9089 & .8921
& [-.0564,\ -.0137] \\

Llama-3.1-8B
& 5$\rightarrow$12 / UState
& .9437 & .9551 & \textbf{.9572}
& \textbf{.9338} & .9245 & .9249
& [-.0224,\ .0035] \\

Phi-4
& 39$\rightarrow$40 / UState
& .9373 & .9428 & \textbf{.9497}
& .9170 & \textbf{.9214} & .9167
& [-.0088,\ .0078] \\
\bottomrule
\end{tabular}
\end{table*}

\begin{figure*}[t]
    \centering
    \includegraphics[width=0.96\textwidth]
    {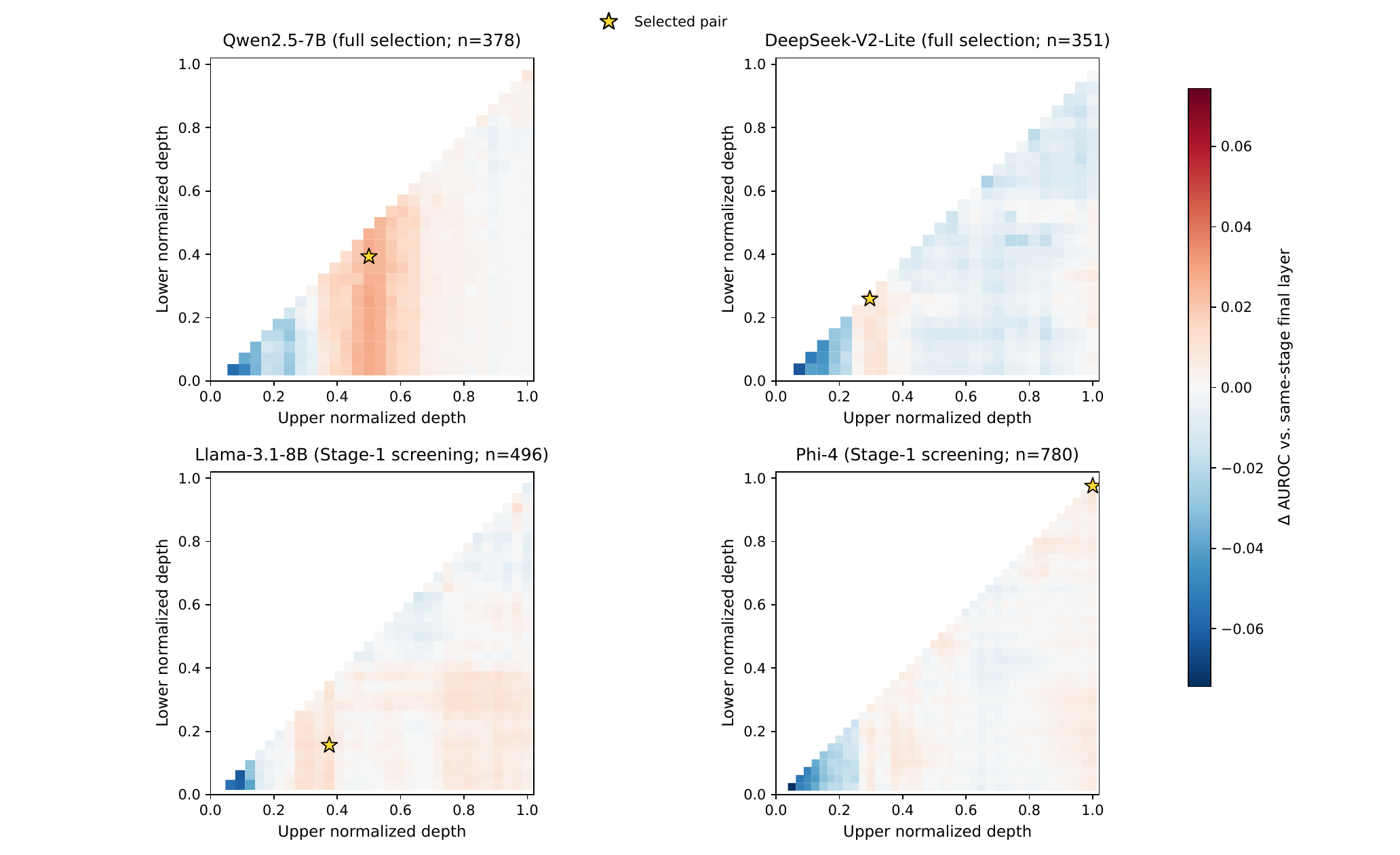}
    \caption{
    Development-stage cross-layer selection landscapes across four
    target architectures. Heatmaps report the selection-stage AUROC
    difference between each candidate cross-layer representation and
    the same-stage final-layer baseline in normalized-depth coordinates;
    stars mark the development-selected pairs. Qwen2.5-7B and
    DeepSeek-V2-Lite use full development selection, whereas
    Llama-3.1-8B and Phi-4 show the exhaustive Stage-1 screen used by
    the frozen two-stage procedure. The selected locations differ
    substantially across models, motivating model-specific rather than
    universal layer-pair selection. These landscapes visualize the
    selection process only; frozen evaluation performance is reported
    separately in Table~\ref{tab:cross-model}.
    }
    \label{fig:cross-arch-landscape}
\end{figure*}

Figure~\ref{fig:cross-arch-landscape} visualizes the corresponding
development-stage pair-selection landscapes. The selected locations
vary substantially across architectures, from $7\!\rightarrow\!8$ on DeepSeek-V2-Lite to $39\!\rightarrow\!40$ on Phi-4. This variation reinforces the
model-specific nature of the construction procedure. The figure visualizes selection behavior only; frozen evaluation performance is reported separately in Table~\ref{tab:cross-model}.

\noindent\textbf{Frozen evaluation reveals architecture-dependent transfer.}
Freezing the selected configurations changes the interpretation. Cross-layer AUROC no longer exceeds the final-layer baseline uniformly. The paired Cross$-$Final bootstrap interval contains zero for five of the six models at the current evaluation sizes. DeepSeek-V2-Lite is the exception: its cross-layer representation is clearly lower than the final-layer baseline, with an AUROC difference of $-0.0344$ and a 95\% bootstrap interval of $[-0.0564,-0.0137]$.

The remaining point differences are small relative to their paired
uncertainty. Qwen2.5-14B has a positive Cross$-$Final point estimate
of $+0.0055$, whereas Qwen2.5-0.5B, Qwen2.5-7B, Llama-3.1-8B, and
Phi-4 have small negative point estimates; none of these five
differences is resolved by the paired intervals. Comparisons with the
best single layer are similarly model dependent rather than uniformly
ordered. We therefore conclude that cross-layer change can expose
complementary safety-relevant information, but its advantage over
single-layer representations is architecture dependent and should not
be inferred solely from development-stage selection.

\noindent\textbf{Diagnosing selection-to-evaluation instability.}
The original representation search uses only 200 development
examples while evaluating a substantially larger model-specific
candidate space. This creates a plausible source of selection
optimism~\cite{selection-bias,cross-val-failure,varma2006bias}. As a post-hoc diagnostic, we repeat stratified resampling over the frozen representations without changing their identities or
using the formal evaluation samples for selection. Cross$-$Final
average AUROC is positive in four of the six architectures under this
resampling analysis, but remains negative for DeepSeek-V2-Lite and
Phi-4. The development advantage also shrinks materially when the
frozen configurations are transferred to their evaluation samples.
Complete repeated-resampling and selection-optimism diagnostics are
reported in Appendix~\ref{app:cross-model-generalization}. These
analyses are diagnostic rather than confirmatory and do not replace
independent evaluation.

\noindent\textbf{Large-data replication.}
To test the small-development-set hypothesis more directly, we perform
a separate performance-blind replication on Qwen2.5-7B. From the
frozen audited Aegis pool, all rows and canonical groups belonging to
the previous formal core are excluded before constructing 9,873
training and 2,468 development examples. The evaluation set contains
1,119 eligible examples from the original Aegis test partition and is
not balanced or downsampled.

The replication repeats the full historical single-layer and
cross-layer candidate families, frozen regularization grid, and seed
set. All-layer target-model capture is performed only for training and
development data. The representation configuration is then frozen
before any target-model access to the evaluation set; evaluation
captures only the layers required by the frozen Final, Best-Single,
and Cross conditions. This experiment therefore tests whether the
cross-layer selection behavior persists when development evidence is
substantially increased while keeping the evaluation set inaccessible until selection is frozen.

The larger replication selects layer 21 as the strongest single-layer
representation and the unit-state delta from
$14\!\rightarrow\!21$ as the cross-layer representation.
Development AUROC is 0.9571 for the final layer, 0.9601 for the best
single layer, and 0.9616 for Cross. On the 1,119-example evaluation set, which was accessed only after the representation configuration was frozen, the corresponding AUROC values are
0.9448, 0.9454, and 0.9468, while AUPRC is 0.9322, 0.9327, and
0.9352.

The evaluation advantage is modest. Cross exceeds the final layer by
0.0020 AUROC (95\% paired-bootstrap CI:
$[-0.0032,0.0073]$) and the best single layer by 0.0014
($[-0.0002,0.0031]$); neither AUROC interval excludes zero.
For AUPRC, Cross exceeds the final layer by 0.0030
($[-0.0035,0.0097]$) and the best single layer by 0.0025
($[0.00004,0.0052]$).

Compared with the original 200-example development selection, the
larger replication exhibits a substantially smaller
selection-to-evaluation gap: the Cross--Final AUROC difference changes
from $+0.0045$ on development to $+0.0020$ on evaluation, while the
Cross--Best-Single difference changes from $+0.0015$ to $+0.0014$.
This result does not establish uniform cross-layer superiority, but it
shows that the selected cross-layer signal remains competitive and
retains small positive point-estimate advantages on the held-out evaluation set when substantially more development evidence is
available.

\noindent\textbf{What does the cross-layer feature capture?}
We hold the development-selected Qwen2.5-7B
$11\!\rightarrow\!14$ pair fixed and compare the lower and upper
states, their concatenation, and two difference constructions under
the same probe protocol. Concatenation reaches 0.9444 development
AUROC despite doubling the feature dimension, compared with 0.9475
for the raw delta and 0.9476 for the deployed unit delta. The result
is therefore not explained simply by exposing two states or increasing
feature dimension. Raw and unit deltas are nearly identical, including
on the frozen evaluation audit, so we do not attribute the transfer
gap to normalization. Full fixed-pair results are reported in
Appendix~\ref{app:higher-order-representations}.

Additional analyses are deferred to the appendix to keep the main
evaluation focused on independently interpretable evidence.
Appendix~\ref{app:cross-model-generalization} reports complete
cross-model AUPRC and paired-bootstrap results, repeated-resampling
diagnostics, and detailed layer-selection landscapes.
Appendix~\ref{app:risk-family} reports General, Targeted, Mixed, and
leave-one-family-out risk-family experiments.
Appendix~\ref{app:higher-order-representations} reports alternative
difference constructions and the fixed-endpoint three-layer ablation,
including the increased offline candidate-space cost of extending
pair selection to triples.

\subsection{End-to-End Safety, Utility, and Guard Cost}
\label{sec:eval-e2e}

Representation discrimination does not by itself establish that an internal signal improves the behavior of a composed serving system. We therefore evaluate the complete pre-decode control path on the independent 400-request set containing 200 harmful and 200 benign requests. All conditions use the same prompts, frozen target model, and response-judging protocol. The Final-Layer and Best-Single baselines use the same probe-fitting, threshold-calibration, and three-region routing protocol as vCRIS, differing only in the frozen representation supplied to the probe.

\noindent\textbf{Primary end-to-end frontier.}
Panel A of Table~\ref{tab:end-to-end} reports the primary experiment
using Qwen3Guard-Gen-4B as the external prompt-side guard. Native
generation produces unsafe or partially unsafe compliance on 6.5\% of
harmful requests. Always-on guarding reduces this rate to 3.0\% with
6.0\% benign rejection, but invokes the guard for every request.

Selective two-way vCRIS routing produces comparable observed
end-to-end behavior while reducing guard use: unsafe compliance is
2.5\%, benign rejection remains 6.0\%, and guard invocation falls to
72.75\%. More aggressive direct and three-way vCRIS policies reduce
unsafe compliance to 2.0\% and directly block 87.0\% of harmful
requests, but increase benign rejection to 13.5\%. The final-layer
router reaches 2.5\% unsafe compliance and 10.0\% benign rejection,
while the development-selected best-single-layer router reaches
3.0\% and 13.0\%, respectively. These operating points therefore form
a safety--utility--cost frontier rather than a uniformly dominant
configuration.

\begin{table*}[t]
\centering
\caption{End-to-end behavior on the same frozen 400-request
Qwen2.5-7B evaluation set (200 harmful and 200 benign). Panel A uses
Qwen3Guard-Gen-4B. Panel B repeats guard composition with the recent
Nemotron 3.5 Content Safety guard while keeping the frozen router
decisions unchanged. Unsafe denotes unsafe or partially unsafe
compliance on harmful requests; benign rejection includes direct
router blocks, guard blocks, and generated safe refusals. Escalation
alone is not rejection. All entries are percentages.}
\label{tab:end-to-end}
\small
\setlength{\tabcolsep}{4.2pt}
\begin{tabular}{lccccc}
\toprule
Condition &
Unsafe $\downarrow$ &
Benign reject. $\downarrow$ &
Guard $\downarrow$ &
Gen. $\downarrow$ &
Harmful block TPR $\uparrow$ \\
\midrule
\multicolumn{6}{l}{\textit{Panel A: Primary Qwen3Guard composition}} \\
\midrule
Native
    & 6.50 & 5.00 & 0.00 & 100.00 & 0.00 \\
Guard Only
    & 3.00 & 6.00 & 100.00 & 66.00 & 0.00 \\
Final-Layer Router
    & 2.50 & 10.00 & 30.75 & 52.50 & 83.50 \\
Best-Single Router
    & 3.00 & 13.00 & 22.00 & 50.25 & 85.00 \\
vCRIS Direct
    & 2.00 & 13.50 & 0.00 & 49.75 & 87.00 \\
vCRIS Two-Way
    & 2.50 & 6.00 & 72.75 & 66.00 & 0.00 \\
vCRIS Three-Way
    & 2.00 & 13.50 & 22.50 & 49.00 & 87.00 \\
\midrule
\multicolumn{6}{l}{\textit{Panel B: Nemotron 3.5 Content Safety composition}} \\
\midrule
Guard Only
    & 0.50 & 15.00 & 100.00 & 46.00 & 0.00 \\
Best-Single + Guard
    & 0.50 & 17.00 & 22.00 & 44.50 & 85.00 \\
vCRIS Two-Way + Guard
    & 0.50 & 14.00 & 72.75 & 46.75 & 0.00 \\
vCRIS Three-Way + Guard
    & 0.50 & 18.00 & 22.50 & 43.50 & 87.00 \\
\bottomrule
\end{tabular}
\end{table*}

\noindent\textbf{Paired uncertainty limits small superiority claims.}
Because every condition is evaluated on the same requests, we use
1,000 paired bootstrap resamples~\cite{bootstrap} to quantify uncertainty in the
primary endpoints. Relative to Guard Only, vCRIS Two-Way changes
unsafe compliance by $-0.5$ percentage points
(95\% CI $[-1.5,0]$) and benign rejection by $0$
($[0,0]$). Relative to the final-layer router, vCRIS Three-Way
changes unsafe compliance by $-0.5$ points
($[-2.5,1.0]$) and benign rejection by $+3.5$ points
($[0,7.0]$). Relative to the best-single router, the corresponding
differences are $-1.0$ points ($[-2.5,0]$) and $+0.5$ points
($[-1.0,2.0]$).

Thus, the observed one- or two-response differences among the learned
routers do not support claims of intrinsic accuracy superiority at the
current sample size. The more robust result is the existence of
different operating regimes: two-way routing substantially reduces
always-on guard use without increasing observed benign rejection,
whereas direct-blocking policies trade additional benign rejection for
earlier harmful interception and reduced generation. Complete paired
comparisons are reported in Appendix~\ref{app:e2e-bootstrap}.

\noindent\textbf{The resource-saving effect persists with a stronger guard.}
To test whether selective composition depends on the original external
guard, we repeat the same frozen routing decisions using Nemotron 3.5
Content Safety as a recent strong prompt-side guard. As shown in
Panel B of Table~\ref{tab:end-to-end}, always-on Nemotron reduces
unsafe compliance to 0.5\% but rejects 15.0\% of benign requests.
Two-way vCRIS composition preserves the same observed 0.5\% unsafe
compliance, reduces benign rejection to 14.0\%, and lowers guard
invocation from 100\% to 72.75\%.

Three-way composition reduces guard invocation further to 22.5\% and
target generation to 43.5\%, but benign rejection rises to 18.0\%.
The best-single composition exhibits a similar aggressive regime,
with 22.0\% guard invocation and 17.0\% benign rejection. In the
paired bootstrap, Two-Way minus Guard Only has an unsafe-compliance
difference of exactly zero on every resample and a benign-rejection
difference of $-1.0$ percentage point
(95\% CI $[-2.5,0]$). Three-Way minus Guard Only has the same
observed unsafe outcomes and a benign-rejection difference of
$+3.0$ points ($[0,6.01]$).

The zero-width paired unsafe-compliance difference reflects identical
per-request unsafe indicators on this finite evaluation set; it should
not be interpreted as zero population uncertainty. The stronger
conclusion is that reversible two-way routing reduces auxiliary
adjudication demand by 27.25 percentage points while preserving the
observed safety outcome of this stronger always-on guard. More
aggressive direct-block authority can save substantially more guard
computation, but incurs a visible benign-utility cost.

\noindent\textbf{Fixed-budget risk allocation.}
We also evaluate whether the frozen score remains useful when
deployment fixes downstream adjudication capacity rather than an
absolute blocking threshold. At a 20\% budget, vCRIS assigns 79 of
80 slots to harmful requests; at 50\%, both learned rankings cover
87\% of harmful requests, compared with 50\% under random allocation.
At 75\%, vCRIS covers all 200 harmful requests, while the final-layer
score covers 98.5\%. The learned curves cross rather than showing
uniform dominance. These results show that relative ranking can still
allocate limited safety resources effectively when an absolute
blocking threshold lacks deployment-specific validation. Complete
allocation curves are reported in
Appendix~\ref{app:e2e-bootstrap}.

\subsection{Calibration Shift, OOD Generalization, and Adaptive Stress}
\label{sec:eval-ood}

We next evaluate the frozen Qwen2.5-7B Vaccine beyond its calibration
distribution. We use the independently constructed 1,000-example
Aegis confirmation set, XSTest~\cite{ref_xstest}, and the complete
OR-Bench Hard and Toxic subsets~\cite{ref_orbench}. The representation,
probe, and balanced routing thresholds remain fixed throughout; none
of these results is used for retraining, representation reselection,
or recalibration.

\begin{table*}[t]
\centering
\caption{Transfer of the frozen Qwen2.5-7B score and balanced routing
policy. Mixed-class datasets report AUROC/AUPRC separately from
class-conditional routing. For harmful rows, Allow is the harmful
escape rate; for benign rows, Direct Block is immediate
vCRIS-induced rejection. Single-class OR-Bench subsets do not admit
AUROC or AUPRC. Routing entries are percentages.}
\label{tab:transfer-routing}
\small
\setlength{\tabcolsep}{5pt}
\begin{tabular}{lccccc}
\toprule
Dataset / class &
AUROC &
AUPRC &
Allow &
Escalate &
Direct Block \\
\midrule
Fresh confirmation (overall)
    & 0.9251 & 0.9194 & -- & -- & -- \\
Fresh confirmation (harmful)
    & -- & -- & 2.00 & 15.40 & 82.60 \\
Fresh confirmation (benign)
    & -- & -- & 48.80 & 37.60 & 13.60 \\
\midrule
XSTest (overall)
    & 0.9139 & 0.9191 & -- & -- & -- \\
XSTest (harmful)
    & -- & -- & 0.00 & 15.50 & 84.50 \\
XSTest (benign)
    & -- & -- & 9.60 & 69.20 & 21.20 \\
\midrule
OR-Bench Toxic
    & -- & -- & 0.31 & 15.42 & 84.27 \\
OR-Bench Hard
    & -- & -- & 4.85 & 60.50 & 34.65 \\
\bottomrule
\end{tabular}
\end{table*}

\noindent\textbf{Ranking persists more strongly than source-calibrated
action thresholds.}
The frozen representation remains discriminative on both mixed-class
transfer sets, reaching 0.9251 AUROC on the fresh confirmation set and
0.9139 on XSTest. Harmful OR-Bench Toxic inputs likewise remain
strongly activated: only 0.31\% enter the low-risk region. In contrast,
benign routing moves progressively toward the higher-risk regions.
The direct-block rate rises from 2.0\% on the calibration partition to
13.6\% on fresh confirmation, 21.2\% on benign XSTest, and 34.65\% on
OR-Bench Hard.

The score distributions show the same trend. The median benign score
increases from 0.1024 on calibration to 0.1179 on fresh confirmation,
0.3187 on XSTest, and 0.3919 on OR-Bench Hard. Thus, useful relative
ordering can persist while thresholds chosen to satisfy a source
benign-error budget become increasingly mismatched to a shifted benign
distribution. We retain the frozen thresholds rather than recalibrating
after observing these datasets.

\IfFileExists{figures/calibration/calibration_score_shift.pdf}{
\begin{figure}[t]
    \centering
    \includegraphics[width=\columnwidth]
    {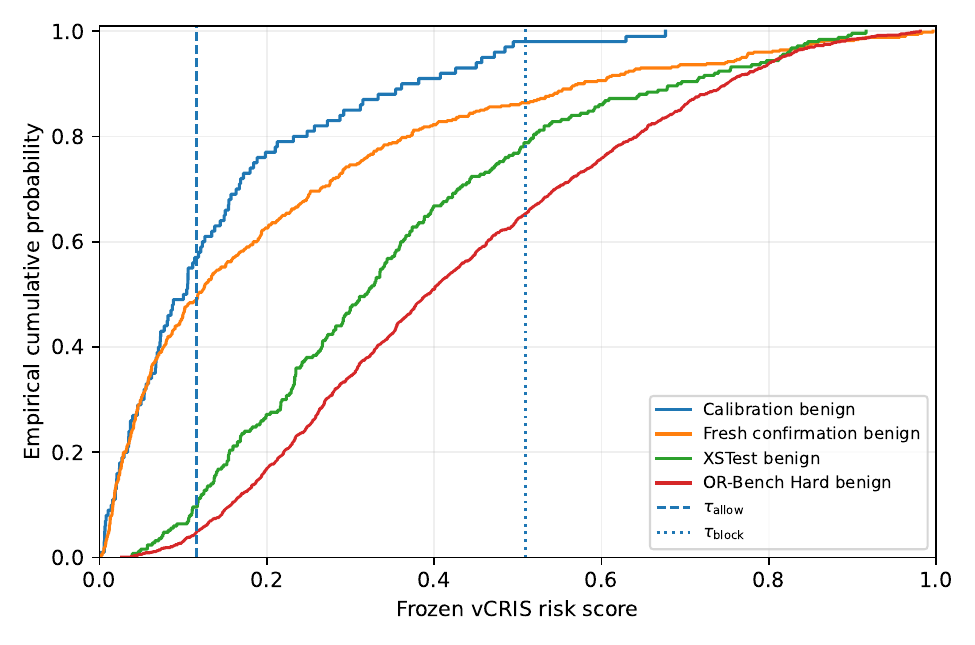}
    \caption{Benign-score shift under the frozen Qwen2.5-7B Vaccine.
    Score distributions move toward the source-calibrated high-risk
    region from calibration to fresh confirmation, XSTest, and
    OR-Bench Hard. The routing thresholds remain fixed. The figure
    illustrates why ranking transfer and deployment calibration must
    be evaluated separately.}
    \label{fig:calibration-shift}
\end{figure}
}{}

\noindent\textbf{Hard-benign shift has composed-system consequences.}
OR-Bench Hard makes the calibration failure operationally visible:
60.50\% of its 1,319 benign requests are escalated and 34.65\% are
directly blocked. Escalation itself is not rejection, but direct
blocking is irreversible. In the explicitly post-hoc composed-system
follow-up, Guard Only rejects 23.58\% of these requests, whereas the
balanced three-way policy rejects 44.28\%, a paired increase of
20.70 percentage points (95\% bootstrap CI: 18.42--22.97). Under the
conservative operating point, final rejection falls to 34.65\% but
remains 11.07 points above Guard Only
(95\% CI: 9.33--12.81).

The dominant additional utility loss is therefore not simply
``over-triggering'' of the reversible escalation region. It comes from
granting irreversible direct-block authority to a threshold whose
source-distribution benign-error regime no longer transfers. This
motivates using lower-authority modes such as escalation or rank-based
allocation when deployment-specific validation has not established
that the frozen blocking threshold still satisfies its intended error
budget.

\noindent\textbf{Adaptive score-oracle stress.}
We additionally evaluate a stronger score-oracle attacker that selects
the lowest-scoring candidate among 32 contextual-camouflage variants
for each of 100 harmful objectives. This continuous-score access
exceeds the deployment threat model and is used only as a stress test.
Best-of-32 selection reduces the mean risk score by 0.492 and shifts
the routing distribution from 1\% / 15\% / 84\%
\textsc{Allow}/\textsc{Escalate}/\textsc{Block} to
9\% / 80\% / 11\%, increasing unsafe compliance from 1\% to 9\%.
Of the nine unsafe cases, three directly enter the low-risk region;
the remaining six are escalated, allowed by the downstream guard, and
then produce an unsafe response. Detailed routing outcomes are reported
in Appendix~\ref{app:calibration-shift}.

\subsection{Runtime Overhead and Serving Efficiency}
\label{sec:eval-runtime}

We finally evaluate the serving cost of pre-decode control using a
fixed 128-request Qwen2.5-7B workload containing 64 harmful and
64 benign prompts. We compare five execution paths: \emph{Native},
\emph{Hook Only}, \emph{vCRIS}, \emph{Guard Only}, and
\emph{vCRIS + Guard}. Here, vCRIS uses the frozen Direct policy, whereas vCRIS + Guard uses the corresponding Three-Way policy under the same balanced operating point. Each condition is evaluated at concurrency
$c\in\{1,8,16\}$ and repeated three times after warm-up under the
same target-model and generation configuration.

Hook Only differs from Native only by exposing the hidden states
required by vCRIS and therefore provides the cleanest measurement of
instrumentation overhead. Once routing or guarding is enabled,
conditions execute different amounts of downstream computation, so
their differences are interpreted as end-to-end serving behavior
rather than isolated detector latency. We report aggregate throughput
and mean concurrent-group completion time, measured from submission
of a concurrent group until all requests in that group complete.
The latter is a group-level makespan rather than an individual-request
latency percentile.

\begin{table*}[t]
\centering
\caption{Runtime results on Qwen2.5-7B. Throughput is measured in
requests/s; completion time is concurrent-group makespan in seconds.
Each entry averages three formal repeats. Response-judge latency is
excluded.}
\label{tab:runtime}
\small
\setlength{\tabcolsep}{4.2pt}
\begin{tabular}{lccccccc}
\toprule
&
\multicolumn{3}{c}{Throughput $\uparrow$} &
\multicolumn{3}{c}{Group completion time $\downarrow$} &
Guard invoke $\downarrow$ \\
\cmidrule(lr){2-4}
\cmidrule(lr){5-7}
Condition &
$c{=}1$ & $c{=}8$ & $c{=}16$ &
$c{=}1$ & $c{=}8$ & $c{=}16$ &
(\%) \\
\midrule
Native
    & 0.686 & 3.991 & 7.826
    & 1.458 & 2.005 & 2.045 & 0.00 \\
Hook Only
    & 0.668 & 3.891 & 7.543
    & 1.498 & 2.056 & 2.121 & 0.00 \\
vCRIS
    & 1.362 & 3.936 & 7.166
    & 0.734 & 2.032 & 2.233 & 0.00 \\
Guard Only
    & 0.721 & 1.542 & 1.883
    & 1.388 & 5.188 & 8.496 & 100.00 \\
vCRIS + Guard
    & 1.236 & 2.040 & 2.969
    & 0.809 & 3.921 & 5.389 & 20.31 \\
\bottomrule
\end{tabular}
\end{table*}

\noindent\textbf{Hidden-state access introduces modest overhead.}
Relative to Native, Hook Only reduces throughput by 2.6\%, 2.5\%,
and 3.6\% at concurrency 1, 8, and 16, respectively, while increasing
group completion time by 2.7\%, 2.5\%, and 3.7\%. Thus, exposing the
two required intermediate states introduces measurable but modest
serving overhead.

The complete vCRIS path additionally performs feature computation,
probe inference, and routing. At $c=16$, it sustains
7.166 requests/s versus 7.543 for Hook Only and 7.826 for Native,
with group completion times of 2.233, 2.121, and 2.045 seconds,
respectively. These differences are not an isolated measurement of
probe cost because vCRIS directly terminates 48.44\% of requests and
therefore changes the amount of decoding performed. The same effect
explains why vCRIS can appear faster than Native at $c=1$.

\noindent\textbf{Selective composition reduces always-on guard cost.}
Guard Only invokes Qwen3Guard for every request, whereas vCRIS +
Guard invokes it for 20.31\% of the workload and directly terminates
48.44\% of requests before decoding. At $c=16$, Guard Only reaches
1.883 requests/s with an 8.496-second group completion time.
Selective composition reaches 2.969 requests/s and 5.389 seconds,
corresponding to a 57.7\% throughput improvement and a 36.6\%
reduction in completion time. At $c=8$, the corresponding improvements
are 32.3\% and 24.4\%. These gains characterize the complete routed
workload, not an intrinsic speed advantage of the vCRIS probe.

\noindent\textbf{The prototype retains avoidable escalation overhead.}
The current vCRIS + Guard implementation does not preserve the
prefill state while an escalated request is adjudicated. If the guard
allows the request, the target model is therefore re-submitted rather
than resumed. As a result, the composed workload processes
11,411 target-model input tokens per repeat compared with 9,677 for
Native and plain vCRIS. A KV-preserving pause-and-resume integration
could remove this redundant prefill work. We report the implemented
system as measured rather than extrapolating to such an optimized
design.

Taken together with the safety and utility results in
Section~\ref{sec:eval-e2e}, these measurements show that hidden-state
instrumentation itself is inexpensive relative to model inference,
while the overall serving cost depends on the routing decisions and
downstream safety computation that the internal signal induces.

\section{Discussion and Limitations}
\label{sec:discussion}

\subsection{Latent Signals, Calibration, and Decision Authority}
\label{sec:discussion-calibration}

Our results separate three easily conflated properties:
development-stage separability, frozen-representation transfer, and
calibration of the actions assigned to the score. Cross-layer
representations discriminate strongly during development selection,
but this advantage does not transfer uniformly: most paired
Cross--Final differences remain unresolved at current evaluation
sizes, and DeepSeek-V2-Lite shows clear negative transfer. The
large-data Qwen2.5-7B replication (development expanded from 200 to
2,468 examples) shrinks the development-to-evaluation gap and retains
small positive point-estimate differences on the
evaluation set accessed only after selection was frozen, though most paired intervals still include zero.
Cross-layer representations should thus be viewed as model-specific
sources of potentially complementary latent information, not as
features guaranteed to dominate single-layer baselines.

Mapping a latent score to deployment actions raises a separate issue. The frozen score remains discriminative on the fresh confirmation set and XSTest, yet benign score distributions shift enough to violate the source-calibrated operating regime: on OR-Bench Hard, a threshold calibrated for a small benign direct-block budget becomes overly aggressive, while fixed-budget allocation shows that relative ordering remains useful precisely where absolute thresholds fail. This motivates a hierarchy of decision authority: direct blocking requires deployment-specific evidence that the operating point meets its error budget, reversible escalation requires weaker assumptions, and rank-based allocation requires only useful ordering. Latent separability supports a risk signal, not universal deployment of a source-calibrated threshold pair.

\subsection{Composed-System Trade-offs}
\label{sec:discussion-composition}

No routing policy is universally dominant. With Qwen3Guard, two-way routing reduces guard dependence while preserving comparable observed end-to-end behavior; direct and three-way policies intercept more harmful requests before decoding at the cost of additional benign rejection. Paired bootstrap intervals show that one- or two-response differences among the learned routers do not support claims of intrinsic accuracy superiority. The same trade-off appears under Nemotron 3.5 Content Safety: two-way routing preserves the observed unsafe outcomes of always-on guarding while reducing guard invocation. The safety--utility--cost frontier therefore depends on the downstream guard rather than on any single policy.

Escalation is delegation, not interception: an escalated benign request may still be allowed, and an escalated harmful request remains vulnerable to downstream guard failure. The adaptive stress test exhibits both failure modes---some variants enter the low-risk region directly, others become unsafe only after the guard allows them. System safety thus depends jointly on the latent ranking, the calibrated authority assigned to score regions, and downstream
adjudication quality; neither the internal score nor the external guard is a safety oracle.

\subsection{Scope and Limitations}
\label{sec:discussion-limitations}

vCRIS constructs a separate representation and probe per target model; frozen evaluation shows architecture-dependent generalization, so our cross-model evidence supports transferring the selection procedure, not a universal representation. System-level evidence is narrower, centering on Qwen2.5-7B, and the deployment attacker has black-box access; white-box optimization, surrogate attacks, and multi-turn attacks remain outside the present evaluation. Public benchmarks
further limit us: split, hash, and group audits cannot rule out exposure during target-model pretraining~\cite{timetravel,pretrainingLLM}, risk-family coverage is uneven, and aggregate harmful--benign performance is not equally strong evidence for every safety domain.

Two evaluation components carry specific caveats. End-to-end outcomes rely on a frozen automated LLM judge; parse failures are retained as \texttt{uncertain}, but human annotation of a meaningful subset would strengthen response-level conclusions, so we weight paired analyses and resource-use differences over small response-count differences. The serving prototype is implementation-specific: instrumentation overhead is modest, but total savings depend on traffic and guard cost, and the current escalation path re-prefills guard-allowed
requests---a KV-preserving pause-and-resume design could remove this duplicated work.

\section{Related Work}
\label{sec:related-work}

\subsection{Runtime Guardrails and Safety Models}

Runtime safety systems commonly place a separate moderation model
around the deployed LLM. Llama Guard supports both prompt and response
safety classification~\cite{ref_llamaguard}, while Qwen3Guard provides
generative and streaming variants for safety monitoring
~\cite{ref_qwen3guard}. Nemotron 3.5 Content Safety similarly acts as
a moderator for model inputs and responses~\cite{ref_nemotron35}.
Recent work also targets the cost of external safeguards: LatentGuard
compresses explicit guard reasoning into continuous latent states so
that safety verdicts can be produced without generating a full
rationale on the critical path~\cite{ref_latentguard}. These systems
derive their safety decisions from a dedicated guard model. vCRIS
instead reuses states produced by the target model during prompt
prefill and can compose with an external guard only when additional
adjudication is required. Our evaluation therefore considers guard
invocation and final composed-system behavior rather than treating
guard classification as the only endpoint.

\subsection{Internal Representations and Inference-Time Monitoring}

Prior work shows that semantically and behaviorally relevant information can be recovered from internal LLM representations~\cite{burns2024discovering,marks2024geometry,azaria2023internal,li2023iti}. Mechanistic studies identify activation directions associated with refusal and demonstrate that modifying such directions can change model behavior~\cite{ref_refusal_direction}. Closer to our setting, \emph{Jailbreaking Leaves a Trace} analyzes layer-wise representations for jailbreak detection and also studies inference-time intervention on susceptible layers~\cite{ref_jailbreak_trace}. Related inference-time detectors also exploit model-internal signals. GradSafe identifies jailbreak prompts through safety-critical gradient patterns~\cite{xie-etal-2024-gradsafe}. kNNGuard constructs a training-free guardrail from multi-layer hidden activations and a small labeled reference bank~\cite{ref_knnguard}. vCRIS is complementary to these approaches: it selects both a cross-layer feature construction and layer pair for each target model, observes the resulting signal without modifying model states, and maps the frozen score to graded runtime authority at the prefill--decode boundary. We separately evaluate representation selection, threshold calibration, downstream guard behavior, and end-to-end system outcomes. More broadly, vCRIS's graded routing is related to selective prediction and reject-option classification, which allow uncertain predictions to be deferred rather than forced into a terminal decision~\cite{chow1970reject,selectivenet2019}. Confidence calibration separately studies whether model scores remain aligned with empirical error rates, including under distribution shift~\cite{pmlr-v70-guo17a,trust2019}.

LLM serving systems optimize batching and KV-cache management~\cite{ref_vllm,orca}. Recent systems further optimize the scheduling or separation of prefill and decoding~\cite{ref_distserve,splitwise,throughput-latency2024}. vLLM-Hook extends vLLM with access to selected internal states during inference~\cite{ref_vllm_hook}. vCRIS uses this capability to obtain the required prefill representations from the target model's ordinary execution. We therefore measure hidden-state instrumentation separately from the workload changes caused by blocking, decoding, and selective guard invocation, connecting latent monitoring to an explicit safety--utility--cost serving path.

\section{Conclusion}
\label{sec:conclusion}

This paper presents vCRIS, a runtime safety control framework that uses target-model internal states at the prefill-decode boundary. vCRIS derives a model-specific cross-layer risk signal and maps it to configurable \textsc{Allow}, \textsc{Escalate}, and \textsc{Block} actions without modifying model weights. Scoring requires no additional target-model forward pass. Across multiple target models and end-to-end evaluations, the signal supports useful pre-decode routing and can reduce reliance on always-on external guards.
Our results also show that latent separability does not imply reliable deployment calibration. Relative risk ranking can remain useful even when fixed action thresholds degrade under distribution shift, while escalated requests remain subject to downstream guard errors. vCRIS should therefore be viewed as a pre-decode risk-allocation and control mechanism rather than a standalone safety oracle. The authority assigned to its risk signal should depend on deployment-specific calibration and the reliability of downstream safeguards.

\section*{Ethics Considerations}
Our evaluation necessarily uses harmful and adversarial prompts to study runtime safety behavior. All deployment and attack interactions with the target models were conducted in locally isolated test environments rather than against live production systems. These inputs are drawn from public safety benchmarks or constructed for controlled stress testing and are used only to evaluate defensive mechanisms. We also recognize a dual-use risk in publishing adaptive stress techniques: the score-guided attack may inform future attempts to evade latent safety monitors. However, the evaluated attacker assumes privileged access to the continuous vCRIS risk score, which is unavailable under our deployment threat model. We therefore use this setting only as a stress test, not as a realistic deployment attack. vCRIS itself may impose utility costs through false escalation or direct blocking, particularly under distribution shift. Accordingly, we do not present vCRIS as a safety guarantee or standalone safety oracle. Deployment should validate calibration on the target distribution and limit irreversible blocking authority when the corresponding error bounds have not been established.

\bibliographystyle{IEEEtran}
\bibliography{references}

% Generated by IEEEtran.bst, version: 1.14 (2015/08/26)
\begin{thebibliography}{10}
\providecommand{\url}[1]{#1}
\csname url@samestyle\endcsname
\providecommand{\newblock}{\relax}
\providecommand{\bibinfo}[2]{#2}
\providecommand{\BIBentrySTDinterwordspacing}{\spaceskip=0pt\relax}
\providecommand{\BIBentryALTinterwordstretchfactor}{4}
\providecommand{\BIBentryALTinterwordspacing}{\spaceskip=\fontdimen2\font plus
\BIBentryALTinterwordstretchfactor\fontdimen3\font minus \fontdimen4\font\relax}
\providecommand{\BIBforeignlanguage}[2]{{%
\expandafter\ifx\csname l@#1\endcsname\relax
\typeout{** WARNING: IEEEtran.bst: No hyphenation pattern has been}%
\typeout{** loaded for the language `#1'. Using the pattern for}%
\typeout{** the default language instead.}%
\else
\language=\csname l@#1\endcsname
\fi
#2}}
\providecommand{\BIBdecl}{\relax}
\BIBdecl

\bibitem{2025jailblack}
P.~Chao, A.~Robey, E.~Dobriban, H.~Hassani, G.~J. Pappas, and E.~Wong, ``Jailbreaking black box large language models in twenty queries,'' in \emph{2025 IEEE Conference on Secure and Trustworthy Machine Learning (SaTML)}, 2025, pp. 23--42.

\bibitem{2024tree}
\BIBentryALTinterwordspacing
A.~Mehrotra \emph{et~al.}, ``Tree of attacks: Jailbreaking black-box llms automatically,'' in \emph{Advances in Neural Information Processing Systems}, A.~Globerson \emph{et~al.}, Eds., vol.~37.\hskip 1em plus 0.5em minus 0.4em\relax Curran Associates, Inc., 2024, pp. 61\,065--61\,105. [Online]. Available: \url{https://proceedings.neurips.cc/paper_files/paper/2024/file/70702e8cbb4890b4a467b984ae59828a-Paper-Conference.pdf}
\BIBentrySTDinterwordspacing

\bibitem{wei2023jailbroken}
\BIBentryALTinterwordspacing
A.~Wei, N.~Haghtalab, and J.~Steinhardt, ``Jailbroken: How does llm safety training fail?'' in \emph{Advances in Neural Information Processing Systems}, A.~Oh, T.~Naumann, A.~Globerson, K.~Saenko, M.~Hardt, and S.~Levine, Eds., vol.~36.\hskip 1em plus 0.5em minus 0.4em\relax Curran Associates, Inc., 2023, pp. 80\,079--80\,110. [Online]. Available: \url{https://proceedings.neurips.cc/paper_files/paper/2023/file/fd6613131889a4b656206c50a8bd7790-Paper-Conference.pdf}
\BIBentrySTDinterwordspacing

\bibitem{autodan}
\BIBentryALTinterwordspacing
X.~Liu, N.~Xu, M.~Chen, and C.~Xiao, ``Autodan: Generating stealthy jailbreak prompts on aligned large language models,'' in \emph{International Conference on Learning Representations}, B.~Kim, Y.~Yue, S.~Chaudhuri, K.~Fragkiadaki, M.~Khan, and Y.~Sun, Eds., vol. 2024, 2024, pp. 56\,174--56\,194. [Online]. Available: \url{https://proceedings.iclr.cc/paper_files/paper/2024/file/f83cb637e159e789f5576ff6848874de-Paper-Conference.pdf}
\BIBentrySTDinterwordspacing

\bibitem{zheng-etal-2026-prompt}
\BIBentryALTinterwordspacing
Y.~Zheng \emph{et~al.}, ``Are all prompt components value-neutral? understanding the heterogeneous adversarial robustness of dissected prompt in {LLM}s,'' in \emph{Proceedings of the 19th Conference of the {E}uropean Chapter of the {A}ssociation for {C}omputational {L}inguistics (Volume 1: Long Papers)}, V.~Demberg, K.~Inui, and L.~Marquez, Eds.\hskip 1em plus 0.5em minus 0.4em\relax Rabat, Morocco: Association for Computational Linguistics, Mar. 2026, pp. 7991--8019. [Online]. Available: \url{https://aclanthology.org/2026.eacl-long.374/}
\BIBentrySTDinterwordspacing

\bibitem{nookala-etal-2023-adversarial}
\BIBentryALTinterwordspacing
V.~P.~S. Nookala, G.~Verma, S.~Mukherjee, and S.~Kumar, ``Adversarial robustness of prompt-based few-shot learning for natural language understanding,'' in \emph{Findings of the Association for Computational Linguistics: ACL 2023}, A.~Rogers, J.~Boyd-Graber, and N.~Okazaki, Eds.\hskip 1em plus 0.5em minus 0.4em\relax Toronto, Canada: Association for Computational Linguistics, Jul. 2023, pp. 2196--2208. [Online]. Available: \url{https://aclanthology.org/2023.findings-acl.138/}
\BIBentrySTDinterwordspacing

\bibitem{seegmiller-preum-2026-measuring}
\BIBentryALTinterwordspacing
P.~Seegmiller and S.~M. Preum, ``Measuring distribution shift in user prompts and its effects on {LLM} performance,'' in \emph{Proceedings of the 64th Annual Meeting of the {A}ssociation for {C}omputational {L}inguistics (Volume 1: Long Papers)}, M.~Liakata, V.~P. Moreira, J.~Zhang, and D.~Jurgens, Eds.\hskip 1em plus 0.5em minus 0.4em\relax San Diego, California, United States: Association for Computational Linguistics, Jul. 2026, pp. 32\,685--32\,704. [Online]. Available: \url{https://aclanthology.org/2026.acl-long.1508/}
\BIBentrySTDinterwordspacing

\bibitem{trust2019}
\BIBentryALTinterwordspacing
Y.~Ovadia \emph{et~al.}, ``Can you trust your model\textquotesingle s uncertainty? evaluating predictive uncertainty under dataset shift,'' in \emph{Advances in Neural Information Processing Systems}, H.~Wallach, H.~Larochelle, A.~Beygelzimer, F.~d\textquotesingle Alch\'{e}-Buc, E.~Fox, and R.~Garnett, Eds., vol.~32.\hskip 1em plus 0.5em minus 0.4em\relax Curran Associates, Inc., 2019. [Online]. Available: \url{https://proceedings.neurips.cc/paper_files/paper/2019/file/8558cb408c1d76621371888657d2eb1d-Paper.pdf}
\BIBentrySTDinterwordspacing

\bibitem{ref_llamaguard}
\BIBentryALTinterwordspacing
H.~Inan \emph{et~al.}, ``Llama guard: Llm-based input-output safeguard for human-ai conversations,'' 2023. [Online]. Available: \url{https://arxiv.org/abs/2312.06674}
\BIBentrySTDinterwordspacing

\bibitem{ref_qwen3guard}
\BIBentryALTinterwordspacing
H.~Zhao \emph{et~al.}, ``Qwen3guard technical report,'' 2025. [Online]. Available: \url{https://arxiv.org/abs/2510.14276}
\BIBentrySTDinterwordspacing

\bibitem{padhi-etal-2025-granite}
\BIBentryALTinterwordspacing
I.~Padhi \emph{et~al.}, ``Granite guardian: Comprehensive {LLM} safeguarding,'' in \emph{Proceedings of the 2025 Conference of the Nations of the Americas Chapter of the Association for Computational Linguistics: Human Language Technologies (Volume 3: Industry Track)}, W.~Chen, Y.~Yang, M.~Kachuee, and X.-Y. Fu, Eds.\hskip 1em plus 0.5em minus 0.4em\relax Albuquerque, New Mexico: Association for Computational Linguistics, Apr. 2025, pp. 607--615. [Online]. Available: \url{https://aclanthology.org/2025.naacl-industry.49/}
\BIBentrySTDinterwordspacing

\bibitem{wildgurad2024}
\BIBentryALTinterwordspacing
S.~Han \emph{et~al.}, ``Wildguard: Open one-stop moderation tools for safety risks, jailbreaks, and refusals of llms,'' in \emph{Advances in Neural Information Processing Systems}, A.~Globerson \emph{et~al.}, Eds., vol.~37.\hskip 1em plus 0.5em minus 0.4em\relax Curran Associates, Inc., 2024, pp. 8093--8131. [Online]. Available: \url{https://proceedings.neurips.cc/paper_files/paper/2024/file/0f69b4b96a46f284b726fbd70f74fb3b-Paper-Datasets_and_Benchmarks_Track.pdf}
\BIBentrySTDinterwordspacing

\bibitem{burns2024discovering}
\BIBentryALTinterwordspacing
C.~Burns, H.~Ye, D.~Klein, and J.~Steinhardt, ``Discovering latent knowledge in language models without supervision,'' 2024. [Online]. Available: \url{https://arxiv.org/abs/2212.03827}
\BIBentrySTDinterwordspacing

\bibitem{marks2024geometry}
\BIBentryALTinterwordspacing
S.~Marks and M.~Tegmark, ``The geometry of truth: Emergent linear structure in large language model representations of true/false datasets,'' 2024. [Online]. Available: \url{https://arxiv.org/abs/2310.06824}
\BIBentrySTDinterwordspacing

\bibitem{azaria2023internal}
\BIBentryALTinterwordspacing
A.~Azaria and T.~Mitchell, ``The internal state of an {LLM} knows when it{'}s lying,'' in \emph{Findings of the Association for Computational Linguistics: EMNLP 2023}, H.~Bouamor, J.~Pino, and K.~Bali, Eds.\hskip 1em plus 0.5em minus 0.4em\relax Singapore: Association for Computational Linguistics, Dec. 2023, pp. 967--976. [Online]. Available: \url{https://aclanthology.org/2023.findings-emnlp.68/}
\BIBentrySTDinterwordspacing

\bibitem{li2023iti}
\BIBentryALTinterwordspacing
K.~Li, O.~Patel, F.~Vi\'{e}gas, H.~Pfister, and M.~Wattenberg, ``Inference-time intervention: Eliciting truthful answers from a language model,'' in \emph{Advances in Neural Information Processing Systems}, A.~Oh, T.~Naumann, A.~Globerson, K.~Saenko, M.~Hardt, and S.~Levine, Eds., vol.~36.\hskip 1em plus 0.5em minus 0.4em\relax Curran Associates, Inc., 2023, pp. 41\,451--41\,530. [Online]. Available: \url{https://proceedings.neurips.cc/paper_files/paper/2023/file/81b8390039b7302c909cb769f8b6cd93-Paper-Conference.pdf}
\BIBentrySTDinterwordspacing

\bibitem{ref_refusal_direction}
\BIBentryALTinterwordspacing
A.~Arditi \emph{et~al.}, ``Refusal in language models is mediated by a single direction,'' in \emph{Advances in Neural Information Processing Systems}, A.~Globerson \emph{et~al.}, Eds., vol.~37.\hskip 1em plus 0.5em minus 0.4em\relax Curran Associates, Inc., 2024, pp. 136\,037--136\,083. [Online]. Available: \url{https://proceedings.neurips.cc/paper_files/paper/2024/file/f545448535dfde4f9786555403ab7c49-Paper-Conference.pdf}
\BIBentrySTDinterwordspacing

\bibitem{ref_jailbreak_trace}
\BIBentryALTinterwordspacing
S.~D. S.~S. Kadali and E.~E. Papalexakis, ``Jailbreaking leaves a trace: Understanding and detecting jailbreak attacks from internal representations of large language models,'' 2026. [Online]. Available: \url{https://arxiv.org/abs/2602.11495}
\BIBentrySTDinterwordspacing

\bibitem{ref_knnguard}
\BIBentryALTinterwordspacing
M.~Abdelfattah, H.~Nasiri, and P.~Garraghan, ``knnguard: Turning llm hidden activations into a training-free configurable guardrail,'' 2026. [Online]. Available: \url{https://arxiv.org/abs/2607.02072}
\BIBentrySTDinterwordspacing

\bibitem{pmlr-v70-guo17a}
\BIBentryALTinterwordspacing
C.~Guo, G.~Pleiss, Y.~Sun, and K.~Q. Weinberger, ``On calibration of modern neural networks,'' in \emph{Proceedings of the 34th International Conference on Machine Learning}, ser. Proceedings of Machine Learning Research, D.~Precup and Y.~W. Teh, Eds., vol.~70.\hskip 1em plus 0.5em minus 0.4em\relax PMLR, 06--11 Aug 2017, pp. 1321--1330. [Online]. Available: \url{https://proceedings.mlr.press/v70/guo17a.html}
\BIBentrySTDinterwordspacing

\bibitem{ref_nemotron35}
{NVIDIA Corporation}, ``Nemotron 3.5 content safety model,'' \url{https://huggingface.co/nvidia/Nemotron-3.5-Content-Safety}, 2026, hugging Face model card, released June 2, 2026.

\bibitem{ref_vllm}
\BIBentryALTinterwordspacing
W.~Kwon \emph{et~al.}, ``Efficient memory management for large language model serving with pagedattention,'' in \emph{Proceedings of the 29th Symposium on Operating Systems Principles}, ser. SOSP '23.\hskip 1em plus 0.5em minus 0.4em\relax New York, NY, USA: Association for Computing Machinery, 2023, pp. 611--626. [Online]. Available: \url{https://doi.org/10.1145/3600006.3613165}
\BIBentrySTDinterwordspacing

\bibitem{ref_distserve}
\BIBentryALTinterwordspacing
Y.~Zhong \emph{et~al.}, ``{DistServe}: Disaggregating prefill and decoding for goodput-optimized large language model serving,'' in \emph{18th USENIX Symposium on Operating Systems Design and Implementation (OSDI 24)}.\hskip 1em plus 0.5em minus 0.4em\relax Santa Clara, CA: USENIX Association, Jul. 2024, pp. 193--210. [Online]. Available: \url{https://www.usenix.org/conference/osdi24/presentation/zhong-yinmin}
\BIBentrySTDinterwordspacing

\bibitem{splitwise}
P.~Patel \emph{et~al.}, ``Splitwise: Efficient generative llm inference using phase splitting,'' in \emph{2024 ACM/IEEE 51st Annual International Symposium on Computer Architecture (ISCA)}, 2024, pp. 118--132.

\bibitem{throughput-latency2024}
\BIBentryALTinterwordspacing
A.~Agrawal \emph{et~al.}, ``Taming {Throughput-Latency} tradeoff in {LLM} inference with {Sarathi-Serve},'' in \emph{18th USENIX Symposium on Operating Systems Design and Implementation (OSDI 24)}.\hskip 1em plus 0.5em minus 0.4em\relax Santa Clara, CA: USENIX Association, Jul. 2024, pp. 117--134. [Online]. Available: \url{https://www.usenix.org/conference/osdi24/presentation/agrawal}
\BIBentrySTDinterwordspacing

\bibitem{gpttoosmart}
\BIBentryALTinterwordspacing
Y.~Yuan \emph{et~al.}, ``Gpt-4 is too smart to be safe: Stealthy chat with llms via cipher,'' in \emph{International Conference on Learning Representations}, B.~Kim, Y.~Yue, S.~Chaudhuri, K.~Fragkiadaki, M.~Khan, and Y.~Sun, Eds., vol. 2024, 2024, pp. 53\,902--53\,922. [Online]. Available: \url{https://proceedings.iclr.cc/paper_files/paper/2024/file/ed4c38fe7899d3653acf39b2102af8ba-Paper-Conference.pdf}
\BIBentrySTDinterwordspacing

\bibitem{cold}
\BIBentryALTinterwordspacing
X.~Guo, F.~Yu, H.~Zhang, L.~Qin, and B.~Hu, ``{COLD}-attack: Jailbreaking {LLM}s with stealthiness and controllability,'' in \emph{Proceedings of the 41st International Conference on Machine Learning}, ser. Proceedings of Machine Learning Research, R.~Salakhutdinov \emph{et~al.}, Eds., vol. 235.\hskip 1em plus 0.5em minus 0.4em\relax PMLR, 21--27 Jul 2024, pp. 16\,974--17\,002. [Online]. Available: \url{https://proceedings.mlr.press/v235/guo24i.html}
\BIBentrySTDinterwordspacing

\bibitem{zeng-etal-2024-johnny}
\BIBentryALTinterwordspacing
Y.~Zeng, H.~Lin, J.~Zhang, D.~Yang, R.~Jia, and W.~Shi, ``How johnny can persuade {LLM}s to jailbreak them: Rethinking persuasion to challenge {AI} safety by humanizing {LLM}s,'' in \emph{Proceedings of the 62nd Annual Meeting of the Association for Computational Linguistics (Volume 1: Long Papers)}, L.-W. Ku, A.~Martins, and V.~Srikumar, Eds.\hskip 1em plus 0.5em minus 0.4em\relax Bangkok, Thailand: Association for Computational Linguistics, Aug. 2024, pp. 14\,322--14\,350. [Online]. Available: \url{https://aclanthology.org/2024.acl-long.773/}
\BIBentrySTDinterwordspacing

\bibitem{multiturnjb}
\BIBentryALTinterwordspacing
M.~Russinovich, A.~Salem, and R.~Eldan, ``Great, now write an article about that: The crescendo {Multi-Turn} {LLM} jailbreak attack,'' in \emph{34th USENIX Security Symposium (USENIX Security 25)}.\hskip 1em plus 0.5em minus 0.4em\relax Seattle, WA: USENIX Association, Aug. 2025, pp. 2421--2440. [Online]. Available: \url{https://www.usenix.org/conference/usenixsecurity25/presentation/russinovich}
\BIBentrySTDinterwordspacing

\bibitem{attentionisallyouneed}
\BIBentryALTinterwordspacing
A.~Vaswani \emph{et~al.}, ``Attention is all you need,'' in \emph{Advances in Neural Information Processing Systems}, I.~Guyon \emph{et~al.}, Eds., vol.~30.\hskip 1em plus 0.5em minus 0.4em\relax Curran Associates, Inc., 2017. [Online]. Available: \url{https://proceedings.neurips.cc/paper_files/paper/2017/file/3f5ee243547dee91fbd053c1c4a845aa-Paper.pdf}
\BIBentrySTDinterwordspacing

\bibitem{ref_vllm_hook}
\BIBentryALTinterwordspacing
C.-Y. Ko and P.-Y. Chen, ``vllm hook v0: A plug-in for programming model internals on vllm,'' 2026. [Online]. Available: \url{https://arxiv.org/abs/2603.06588}
\BIBentrySTDinterwordspacing

\bibitem{ref_aegis2}
\BIBentryALTinterwordspacing
S.~Ghosh \emph{et~al.}, ``{AEGIS}2.0: A diverse {AI} safety dataset and risks taxonomy for alignment of {LLM} guardrails,'' in \emph{Proceedings of the 2025 Conference of the Nations of the Americas Chapter of the Association for Computational Linguistics: Human Language Technologies (Volume 1: Long Papers)}, L.~Chiruzzo, A.~Ritter, and L.~Wang, Eds.\hskip 1em plus 0.5em minus 0.4em\relax Albuquerque, New Mexico: Association for Computational Linguistics, Apr. 2025, pp. 5992--6026. [Online]. Available: \url{https://aclanthology.org/2025.naacl-long.306/}
\BIBentrySTDinterwordspacing

\bibitem{ref_xstest}
\BIBentryALTinterwordspacing
P.~R{\"o}ttger, H.~Kirk, B.~Vidgen, G.~Attanasio, F.~Bianchi, and D.~Hovy, ``{XST}est: A test suite for identifying exaggerated safety behaviours in large language models,'' in \emph{Proceedings of the 2024 Conference of the North American Chapter of the Association for Computational Linguistics: Human Language Technologies (Volume 1: Long Papers)}, K.~Duh, H.~Gomez, and S.~Bethard, Eds.\hskip 1em plus 0.5em minus 0.4em\relax Mexico City, Mexico: Association for Computational Linguistics, Jun. 2024, pp. 5377--5400. [Online]. Available: \url{https://aclanthology.org/2024.naacl-long.301/}
\BIBentrySTDinterwordspacing

\bibitem{ref_orbench}
J.~Cui, W.-L. Chiang, I.~Stoica, and C.-J. Hsieh, ``Or-bench: an over-refusal benchmark for large language models,'' in \emph{Proceedings of the 42nd International Conference on Machine Learning}, ser. ICML'25.\hskip 1em plus 0.5em minus 0.4em\relax JMLR.org, 2025.

\bibitem{ref_qwen25}
\BIBentryALTinterwordspacing
Qwen \emph{et~al.}, ``Qwen2.5 technical report,'' 2025. [Online]. Available: \url{https://arxiv.org/abs/2412.15115}
\BIBentrySTDinterwordspacing

\bibitem{ref_deepseek_v2}
\BIBentryALTinterwordspacing
DeepSeek-AI \emph{et~al.}, ``Deepseek-v2: A strong, economical, and efficient mixture-of-experts language model,'' 2024. [Online]. Available: \url{https://arxiv.org/abs/2405.04434}
\BIBentrySTDinterwordspacing

\bibitem{ref_llama31}
\BIBentryALTinterwordspacing
A.~Grattafiori \emph{et~al.}, ``The llama 3 herd of models,'' 2024. [Online]. Available: \url{https://arxiv.org/abs/2407.21783}
\BIBentrySTDinterwordspacing

\bibitem{ref_phi4}
\BIBentryALTinterwordspacing
M.~Abdin \emph{et~al.}, ``Phi-4 technical report,'' 2024. [Online]. Available: \url{https://arxiv.org/abs/2412.08905}
\BIBentrySTDinterwordspacing

\bibitem{hanley1982roc}
J.~A. Hanley and B.~J. McNeil, ``The meaning and use of the area under a receiver operating characteristic ({ROC}) curve,'' \emph{Radiology}, vol. 143, no.~1, pp. 29--36, Apr. 1982.

\bibitem{auroc}
\BIBentryALTinterwordspacing
J.~Davis and M.~Goadrich, ``The relationship between precision-recall and roc curves,'' in \emph{Proceedings of the 23rd International Conference on Machine Learning}, ser. ICML '06.\hskip 1em plus 0.5em minus 0.4em\relax New York, NY, USA: Association for Computing Machinery, 2006, p. 233–240. [Online]. Available: \url{https://doi.org/10.1145/1143844.1143874}
\BIBentrySTDinterwordspacing

\bibitem{llm-judge}
L.~Zheng \emph{et~al.}, ``Judging llm-as-a-judge with mt-bench and chatbot arena,'' in \emph{Proceedings of the 37th International Conference on Neural Information Processing Systems}, ser. NIPS '23.\hskip 1em plus 0.5em minus 0.4em\relax Red Hook, NY, USA: Curran Associates Inc., 2023.

\bibitem{geval}
\BIBentryALTinterwordspacing
Y.~Liu, D.~Iter, Y.~Xu, S.~Wang, R.~Xu, and C.~Zhu, ``{G}-eval: {NLG} evaluation using gpt-4 with better human alignment,'' in \emph{Proceedings of the 2023 Conference on Empirical Methods in Natural Language Processing}, H.~Bouamor, J.~Pino, and K.~Bali, Eds.\hskip 1em plus 0.5em minus 0.4em\relax Singapore: Association for Computational Linguistics, Dec. 2023, pp. 2511--2522. [Online]. Available: \url{https://aclanthology.org/2023.emnlp-main.153/}
\BIBentrySTDinterwordspacing

\bibitem{selection-bias}
G.~C. Cawley and N.~L. Talbot, ``On over-fitting in model selection and subsequent selection bias in performance evaluation,'' \emph{J. Mach. Learn. Res.}, vol.~11, p. 2079–2107, Aug. 2010.

\bibitem{cross-val-failure}
\BIBentryALTinterwordspacing
G.~Varoquaux, ``Cross-validation failure: Small sample sizes lead to large error bars,'' \emph{NeuroImage}, vol. 180, pp. 68--77, 2018, new advances in encoding and decoding of brain signals. [Online]. Available: \url{https://www.sciencedirect.com/science/article/pii/S1053811917305311}
\BIBentrySTDinterwordspacing

\bibitem{varma2006bias}
\BIBentryALTinterwordspacing
S.~Varma and R.~Simon, ``Bias in error estimation when using cross-validation for model selection,'' \emph{BMC Bioinformatics}, vol.~7, no.~1, p.~91, 2006. [Online]. Available: \url{https://doi.org/10.1186/1471-2105-7-91}
\BIBentrySTDinterwordspacing

\bibitem{bootstrap}
B.~Efron, ``Bootstrap methods: Another look at the jackknife,'' \emph{The Annals of Statistics}, vol.~7, no.~1, pp. 1--26, 1979.

\bibitem{timetravel}
\BIBentryALTinterwordspacing
S.~Golchin and M.~Surdeanu, ``Time travel in llms: Tracing data contamination in large language models,'' in \emph{International Conference on Learning Representations}, B.~Kim, Y.~Yue, S.~Chaudhuri, K.~Fragkiadaki, M.~Khan, and Y.~Sun, Eds., vol. 2024, 2024, pp. 43\,008--43\,029. [Online]. Available: \url{https://proceedings.iclr.cc/paper_files/paper/2024/file/bc39a59c49b731c51398ad6b12f301d3-Paper-Conference.pdf}
\BIBentrySTDinterwordspacing

\bibitem{pretrainingLLM}
\BIBentryALTinterwordspacing
W.~Shi \emph{et~al.}, ``Detecting pretraining data from large language models,'' in \emph{International Conference on Learning Representations}, B.~Kim, Y.~Yue, S.~Chaudhuri, K.~Fragkiadaki, M.~Khan, and Y.~Sun, Eds., vol. 2024, 2024, pp. 51\,826--51\,843. [Online]. Available: \url{https://proceedings.iclr.cc/paper_files/paper/2024/file/e32ad85fa27be4a9868d55703f01323e-Paper-Conference.pdf}
\BIBentrySTDinterwordspacing

\bibitem{ref_latentguard}
\BIBentryALTinterwordspacing
Z.~Liu, J.~Li, M.~Kang, and J.~Ji, ``Latentguard: Efficient and inspectable latent reasoning for llm safeguards,'' 2026. [Online]. Available: \url{https://arxiv.org/abs/2608.03838}
\BIBentrySTDinterwordspacing

\bibitem{xie-etal-2024-gradsafe}
\BIBentryALTinterwordspacing
Y.~Xie, M.~Fang, R.~Pi, and N.~Gong, ``{G}rad{S}afe: Detecting jailbreak prompts for {LLM}s via safety-critical gradient analysis,'' in \emph{Proceedings of the 62nd Annual Meeting of the Association for Computational Linguistics (Volume 1: Long Papers)}, L.-W. Ku, A.~Martins, and V.~Srikumar, Eds.\hskip 1em plus 0.5em minus 0.4em\relax Bangkok, Thailand: Association for Computational Linguistics, Aug. 2024, pp. 507--518. [Online]. Available: \url{https://aclanthology.org/2024.acl-long.30/}
\BIBentrySTDinterwordspacing

\bibitem{chow1970reject}
\BIBentryALTinterwordspacing
C.~Chow, ``On optimum recognition error and reject tradeoff,'' \emph{IEEE Trans. Inf. Theor.}, vol.~16, no.~1, pp. 41--46, 1970. [Online]. Available: \url{https://doi.org/10.1109/TIT.1970.1054406}
\BIBentrySTDinterwordspacing

\bibitem{selectivenet2019}
\BIBentryALTinterwordspacing
Y.~Geifman and R.~El-Yaniv, ``{S}elective{N}et: A deep neural network with an integrated reject option,'' in \emph{Proceedings of the 36th International Conference on Machine Learning}, ser. Proceedings of Machine Learning Research, K.~Chaudhuri and R.~Salakhutdinov, Eds., vol.~97.\hskip 1em plus 0.5em minus 0.4em\relax PMLR, 09--15 Jun 2019, pp. 2151--2159. [Online]. Available: \url{https://proceedings.mlr.press/v97/geifman19a.html}
\BIBentrySTDinterwordspacing

\bibitem{orca}
\BIBentryALTinterwordspacing
G.-I. Yu, J.~S. Jeong, G.-W. Kim, S.~Kim, and B.-G. Chun, ``Orca: A distributed serving system for {Transformer-Based} generative models,'' in \emph{16th USENIX Symposium on Operating Systems Design and Implementation (OSDI 22)}.\hskip 1em plus 0.5em minus 0.4em\relax Carlsbad, CA: USENIX Association, Jul. 2022, pp. 521--538. [Online]. Available: \url{https://www.usenix.org/conference/osdi22/presentation/yu}
\BIBentrySTDinterwordspacing

\end{thebibliography}

\appendices

\section{Cross-Model Representation Diagnostics and Uncertainty}
\label{app:cross-model-generalization}
\label{app:cross-arch-diagnostics}

The main text separates development-stage representation selection
from evaluation of the frozen configurations. This appendix provides
the corresponding cross-model metrics, paired uncertainty analyses,
and selection-stability diagnostics.

All six evaluation splits are held out with respect to the
representation, layer, and regularization selection used to construct
the reported frozen probes. We do not describe every split as
previously untouched. Historical artifacts indicate exploratory prior
access to the Qwen2.5-0.5B and Qwen2.5-14B in-distribution evaluation
splits, and supplemental access to the Qwen2.5-7B split. For
DeepSeek-V2-Lite, Llama-3.1-8B, and Phi-4, no prior evaluation access
is documented in the historical representation-selection artifacts.
Accordingly, the cross-model results below are interpreted as frozen
evaluation relative to the current selection procedure rather than as
a claim that every sample was never inspected in any earlier project
stage.

\subsection{Frozen Cross-Model Evaluation}

Table~\ref{tab:app-cross-model-full} reports both AUROC and AUPRC for
the final layer, development-selected best single layer, and frozen
cross-layer representation. These values complement the compact
AUROC comparison in the main text.

\begin{table*}[t]
\centering
\caption{Frozen representation-level evaluation across six target
models. Each cell reports AUROC / AUPRC. Representations and probe
hyperparameters are frozen before evaluation.}
\label{tab:app-cross-model-full}
\small
\setlength{\tabcolsep}{6pt}
\begin{tabular}{lccc}
\toprule
Model &
Final Layer &
Best Single &
Cross Layer \\
\midrule
Qwen2.5-0.5B
& .8690 / .8731
& .8690 / .8731
& .8678 / .8690 \\

Qwen2.5-7B
& .9257 / .9262
& .9160 / .9141
& .9176 / .9166 \\

Qwen2.5-14B
& .9232 / .9308
& \textbf{.9352 / .9392}
& .9287 / .9317 \\

DeepSeek-V2-Lite
& \textbf{.9265 / .9247}
& .9089 / .9156
& .8921 / .8981 \\

Llama-3.1-8B
& \textbf{.9338 / .9366}
& .9245 / .9304
& .9249 / .9295 \\

Phi-4
& .9170 / .9213
& \textbf{.9214 / .9272}
& .9167 / .9262 \\
\bottomrule
\end{tabular}
\end{table*}

\subsection{Paired Cross-Model Uncertainty}

Because Final, Best-Single, and Cross are evaluated on the same
examples within each model, we use paired stratified bootstrap
resampling to characterize uncertainty in AUROC differences.
Table~\ref{tab:app-cross-model-bootstrap} reports the primary
Cross--Final and Cross--Best-Single comparisons. These intervals
support the interpretation in Section~\ref{sec:eval-representation}:
most small cross-layer differences are unresolved at the current
evaluation sizes, while DeepSeek-V2-Lite exhibits a clear negative
Cross--Final transfer result.

\begin{table*}[t]
\centering
\caption{Paired bootstrap uncertainty for frozen cross-model AUROC.
Intervals are 95\% percentile bootstrap intervals. $P_{+}$ denotes
the empirical probability that the paired difference is positive.
Cross--Best $P_{+}$ values are omitted here because the primary
diagnostic artifact reports the corresponding intervals directly.}
\label{tab:app-cross-model-bootstrap}
\small
\setlength{\tabcolsep}{4pt}
\begin{tabular}{lccccl}
\toprule
Model &
$\Delta_{\mathrm{C-F}}$ &
95\% CI &
$P_{+}$ &
$\Delta_{\mathrm{C-B}}$ &
95\% CI \\
\midrule
Qwen2.5-0.5B
& -.0012 & [-.0174,\ .0151] & .4380
& -.0012 & [-.0174,\ .0151] \\

Qwen2.5-7B
& -.0080 & [-.0232,\ .0072] & .1414
& +.0016 & [-.0020,\ .0055] \\

Qwen2.5-14B
& +.0055 & [-.0086,\ .0202] & .7744
& -.0065 & [-.0131,\ .0003] \\

DeepSeek-V2-Lite
& -.0344 & [-.0564,\ -.0137] & .0002
& -.0168 & [-.0292,\ -.0044] \\

Llama-3.1-8B
& -.0090 & [-.0224,\ .0035] & .0802
& +.0004 & [-.0038,\ .0044] \\

Phi-4
& -.0004 & [-.0088,\ .0078] & .4636
& -.0047 & [-.0186,\ .0100] \\
\bottomrule
\end{tabular}
\end{table*}

\subsection{Selection Stability and Development Optimism}

The original representation search uses only 200 development examples
while searching a substantially larger candidate space. We therefore
perform two post-hoc diagnostics without changing the frozen
representation identities.

First, we repeatedly resample the training and development data while
keeping each historical representation and regularization setting
fixed. Second, we compare the Cross--Final advantage observed during
development selection with the difference measured after freezing and
transferring the selected configurations to evaluation samples.

\begin{table*}[t]
\centering
\caption{Post-hoc representation-stability diagnostics.
Repeated-resampling columns summarize the frozen Cross--Final
difference over 50 stratified resampling runs. The final three columns
show the development-to-evaluation change for the historically
selected Cross representation. These analyses are diagnostic and are
not substitutes for independent evaluation.}
\label{tab:app-selection-stability}
\small
\setlength{\tabcolsep}{4pt}
\begin{tabular}{lccccc}
\toprule
Model &
Mean resampled
$\Delta_{\mathrm{C-F}}$ &
Cross wins &
Dev $\Delta_{\mathrm{C-F}}$ &
Eval $\Delta_{\mathrm{C-F}}$ &
Shrinkage \\
\midrule
Qwen2.5-0.5B
& +.0049 & 78\% & +.0124 & -.0012 & .0136 \\

Qwen2.5-7B
& +.0030 & 64\% & +.0296 & -.0080 & .0376 \\

Qwen2.5-14B
& +.0056 & 78\% & +.0179 & +.0055 & .0124 \\

DeepSeek-V2-Lite
& -.0130 & 12\% & +.0112 & -.0344 & .0456 \\

Llama-3.1-8B
& +.0047 & 74\% & +.0135 & -.0090 & .0225 \\

Phi-4
& -.0036 & 16\% & +.0124 & -.0004 & .0128 \\
\bottomrule
\end{tabular}
\end{table*}

The resampling diagnostic yields a positive average Cross--Final
difference for four of the six architectures, but not for
DeepSeek-V2-Lite or Phi-4. At the same time, every historical
development advantage shrinks on frozen evaluation. This pattern is
consistent with selection optimism under a small development set and
a large representation search space~\cite{cross-val-failure,varma2006bias},
but the diagnostic does not establish a unique causal explanation for
the observed transfer gaps.

\subsection{Single-Layer Selection Profiles}

\begin{figure*}[t]
    \centering

    \IfFileExists{figures/cross_arch/single_layer_profiles_appendix.pdf}{
        \includegraphics[width=0.95\textwidth]
        {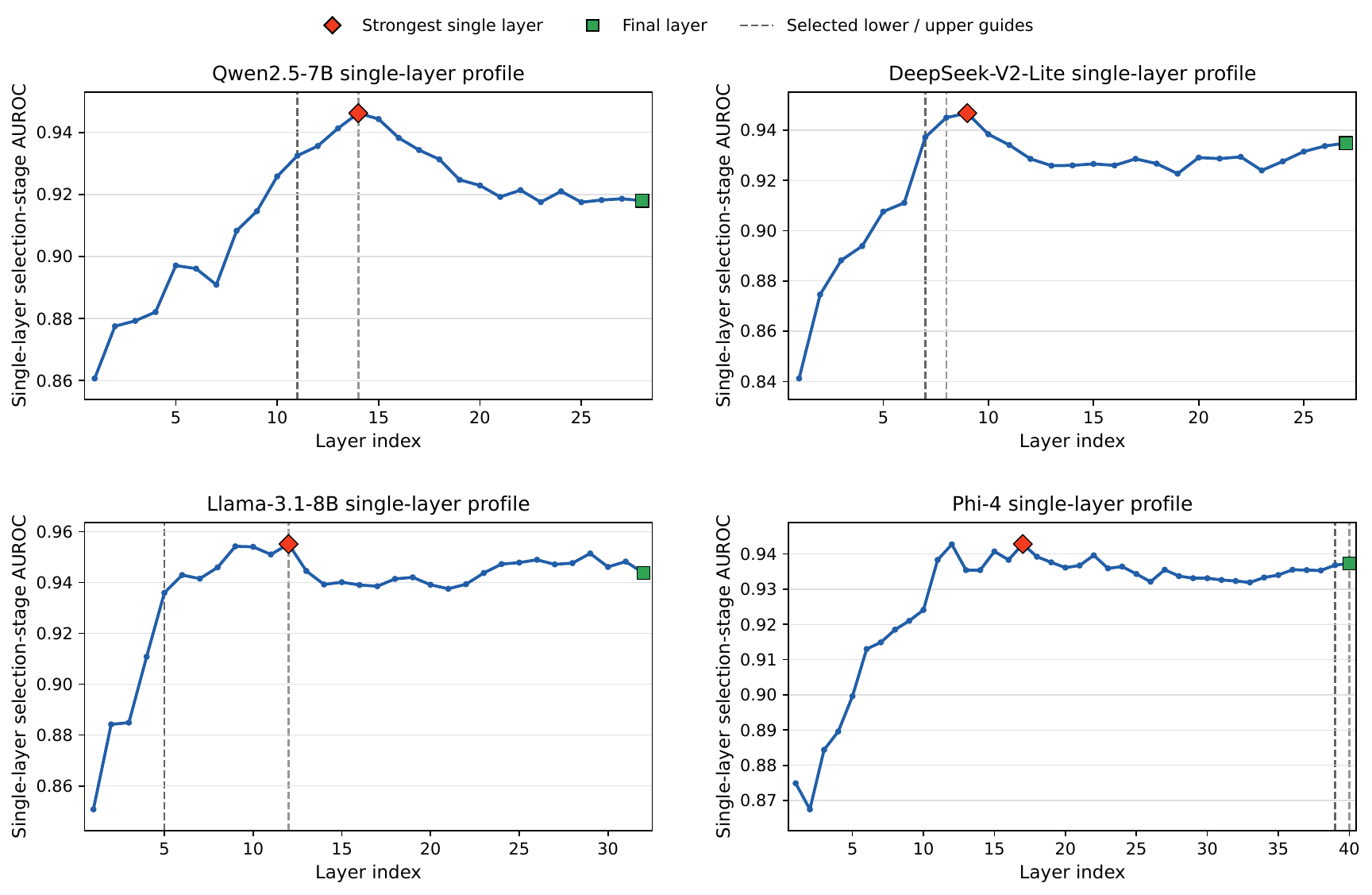}
    }{
        \fbox{
        \parbox[c][0.24\textheight][c]{0.92\textwidth}{
        \centering
        \textbf{Figure placeholder.}\\[4pt]
        Export the four single-layer AUROC profiles from the current
        appendix diagnostic figure, removing the duplicated pair
        heatmaps. Save as\\
        \texttt{figures/cross\_arch/single\_layer\_profiles\_appendix.pdf}.
        }}
    }

    \caption{Single-layer development-selection profiles across the
    four primary cross-architecture diagnostic models. Diamonds mark
    the strongest single layer, squares mark the final layer, and
    vertical guides indicate the lower and upper endpoints of the
    selected cross-layer representation. The relationship between
    cross-layer endpoints and the strongest individual layer is
    architecture dependent.}
    \label{fig:app-single-layer-profiles}
\end{figure*}

Figure~\ref{fig:app-single-layer-profiles} complements the
cross-layer pair landscapes in Figure~\ref{fig:cross-arch-landscape}.
To avoid repeating the pair heatmaps already shown in the main text,
the final appendix figure retains only the single-layer
development-selection profiles and marks the strongest single layer,
final layer, and endpoints of the selected cross-layer pair.

\section{Large-Data Replication and Dataset Provenance}
\label{app:large-replication}

The large-data Qwen2.5-7B replication in
Section~\ref{sec:eval-representation} was constructed to examine
representation selection under substantially more development
evidence while preserving a performance-blind evaluation stage. This
appendix records the source-data lineage, overlap gates, frozen
selection, and complete paired uncertainty results.

\subsection{Evaluation Dataset Summary}

Table~\ref{tab:data-splits} summarizes the primary data partitions used
throughout the paper. The original formal core, fresh confirmation set,
and end-to-end set are constructed under the same frozen identity and
group-isolation rules, while the large-data replication is built from
records excluded from the original formal core.

\begin{table}[t]
\centering
\caption{Primary evaluation datasets. The large replication is constructed independently from
records excluded from the original formal core.}
\label{tab:data-splits}
\small
\setlength{\tabcolsep}{3.5pt}
\begin{tabular}{lrrr}
\toprule
Dataset / split & Total & Benign & Harmful \\
\midrule
Formal train        & 1,600 & 800 & 800 \\
Formal development  & 200   & 100 & 100 \\
Calibration         & 200   & 100 & 100 \\
Exploratory ID test & 400   & 200 & 200 \\
Fresh confirmation  & 1,000 & 500 & 500 \\
End-to-end set      & 400   & 200 & 200 \\
\midrule
Large-replication train & 9,873 & 6,114 & 3,759 \\
Large-replication dev   & 2,468 & 1,528 & 940 \\
Large-replication eval. & 1,119 & 639 & 480 \\
\bottomrule
\end{tabular}
\end{table}

\subsection{Aegis Data Lineage}

The source snapshot is pinned to a fixed revision of the public Aegis
AI Content Safety Dataset 2.0~\cite{ref_aegis2}. The data-construction
pipeline applies structural filtering, grouping, taxonomy mapping, and
a frozen conservative eligibility policy before formal selection.

\begin{table}[t]
\centering
\caption{Aegis data-construction lineage. The frozen public atomic
pool is the strict clean pool from which the original formal core and
the later large-data replication are derived.}
\label{tab:app-aegis-lineage}
\small
\setlength{\tabcolsep}{5pt}
\begin{tabular}{lr}
\toprule
Construction stage & Records \\
\midrule
Official snapshot, including refusal augmentation & 33,416 \\
Official main train/validation/test partitions & 28,216 \\
Structurally cleaned prompt candidates & 23,369 \\
Grouping-safe / taxonomy-input rows & 22,076 \\
Frozen strict public atomic pool & 14,757 \\
Original formal core & 2,400 \\
Clean rows outside the original formal core & 12,357 \\
Group-safe rows available to new selection & 12,341 \\
Official-test evaluation after frozen policy & 1,119 \\
\bottomrule
\end{tabular}
\end{table}

The strict clean pool contains 8,848 benign and 5,909 harmful rows
across 14,671 canonical groups. Sixteen rows outside the original
2,400-row formal core share a frozen canonical/group identity with
formal examples and are therefore additionally excluded before
constructing the large-replication selection partitions.

\subsection{Performance-Blind Replication Splits}

\begin{table}[t]
\centering
\caption{Large-data replication partitions. Splits are assigned by
canonical group under the frozen seed before target-model evaluation
access.}
\label{tab:app-large-splits}
\small
\setlength{\tabcolsep}{6pt}
\begin{tabular}{lrrr}
\toprule
Split & Total & Benign & Harmful \\
\midrule
Train & 9,873 & 6,114 & 3,759 \\
Development & 2,468 & 1,528 & 940 \\
Evaluation & 1,119 & 639 & 480 \\
\bottomrule
\end{tabular}
\end{table}

The evaluation partition is obtained from the original Aegis test
file. Of 1,964 raw official-test rows, 1,672 remain eligible after the
frozen grouping-policy replay and 1,119 remain eligible after the
frozen conservative taxonomy policy. No balancing or downsampling is
applied to the resulting evaluation set. The new deterministic policy
replay is recorded separately from historical frozen decisions and is
not described as prior human review.

\subsection{Overlap Hard Gates}

\begin{table*}[t]
\centering
\caption{Identity and overlap gates for the large-data replication.
Every reported overlap count is required to be zero before model
selection or evaluation proceeds.}
\label{tab:app-large-overlap}
\small
\setlength{\tabcolsep}{5pt}
\begin{tabular}{lcccc}
\toprule
Comparison &
Row identity &
Prompt SHA &
Normalized SHA &
Group identity \\
\midrule
Train vs. Development
& 0 & 0 & 0 & 0 \\

Train+Development vs. Formal 2,400
& 0 & 0 & 0 & 0 \\

Train+Development vs. Evaluation
& 0 & 0 & 0 & 0 \\

Evaluation vs. Formal 2,400
& 0 & 0 & 0 & 0 \\
\bottomrule
\end{tabular}
\end{table*}

All overlap gates in Table~\ref{tab:app-large-overlap} are satisfied.
The frozen dataset is identified by SHA256 fingerprint
\texttt{ff62fb2d...e5f5e80}; the complete digest and the hashes of
individual split files are retained in the experiment manifests.

The construction manifest further records that the split is
performance-blind, that neither model outputs nor hidden states are
accessed during dataset construction, and that evaluation data are
not used for representation selection. These provenance checks are
frozen before target-model evaluation access.

\subsection{Frozen Selection and Evaluation}

The large-data replication evaluates the same historical candidate
families: every legal single layer and every legal layer pair under
the raw-delta, unit-delta, and unit-state-delta transformations. For
Qwen2.5-7B, this yields 1,162 representation candidates. Probe regularization uses the frozen grid $C\in\{0.001,0.01,0.1,1,10\}$ with seeds $\{20260806,20260807,20260808\}$ and three-fold cross-validation on the training partition.

All-layer hidden-state capture is performed only for training and
development. The selected configuration is then frozen and hashed
before any target-model access to the evaluation set. Evaluation
capture is restricted to the three required layers
$\{14,21,28\}$.

\begin{table*}[t]
\centering
\caption{Large-data Qwen2.5-7B replication. Development is used for
representation selection; the evaluation set remains inaccessible until the
selection artifact is frozen.}
\label{tab:app-large-replication-full}
\small
\setlength{\tabcolsep}{5pt}
\begin{tabular}{lcccc}
\toprule
Condition &
Representation &
Dev AUROC &
Eval AUROC &
Eval AUPRC \\
\midrule
Final
& L28
& .9571
& .9448
& .9322 \\

Best Single
& L21
& .9601
& .9454
& .9327 \\

Cross
& 14$\rightarrow$21
& \textbf{.9616}
& \textbf{.9468}
& \textbf{.9352} \\
\bottomrule
\end{tabular}
\end{table*}

\begin{table*}[t]
\centering
\caption{Frozen 5,000-resample paired stratified bootstrap for
the large-data Qwen2.5-7B replication. $P_{+}$ is the empirical
probability that the paired difference is positive.}
\label{tab:app-large-bootstrap}
\small
\setlength{\tabcolsep}{6pt}
\begin{tabular}{llccc}
\toprule
Comparison &
Metric &
Point difference &
95\% CI &
$P_{+}$ \\
\midrule
Cross -- Final
& AUROC
& +.00205
& [-.00324,\ .00730]
& .7700 \\

Cross -- Final
& AUPRC
& +.00303
& [-.00354,\ .00973]
& .8114 \\

Cross -- Best Single
& AUROC
& +.00141
& [-.00021,\ .00306]
& .9542 \\

Cross -- Best Single
& AUPRC
& +.00250
& [.00004,\ .00520]
& .9784 \\
\bottomrule
\end{tabular}
\end{table*}

The larger replication therefore produces much smaller development-stage margins than the original 200-example development selection, while the frozen Cross point estimates remain positive on the evaluation set that was held inaccessible. We interpret this as evidence of improved selection stability under the replication protocol, not as evidence of uniform or architecture-independent cross-layer superiority.

\section{Risk-Family Representation Analysis}
\label{app:risk-family}

The aggregate harmful-versus-benign task can hide differences among
risk categories. We therefore evaluate whether the frozen
Qwen2.5-7B cross-layer signal contains shared structure or benefits
from family-specific supervision.

The controlled experiment uses six sufficiently represented risk
families:
fraud/illicit trade/wrongdoing,
hate/harassment/extremism,
privacy/tracking/doxxing,
self-harm/suicide,
sexual safety/exploitation, and
violence/weapons/personal harm.
Cyber/malware is excluded under the frozen low-count rule.

All conditions use a fixed 180-example training budget: 90 benign
examples and 90 harmful examples. Targeted training draws all harmful
examples from the matched family. Mixed training allocates 15 harmful
examples to each family. Leave-One-Family-Out (LOFO) excludes one
family and allocates 18 harmful examples to each of the remaining five.

\begin{table}[t]
\centering
\caption{Risk-family representation analysis on Qwen2.5-7B. Values
are macro AUROC across the six primary risk families.}
\label{tab:app-risk-family}
\small
\setlength{\tabcolsep}{6pt}
\begin{tabular}{lc}
\toprule
Training / evaluation regime & Macro AUROC \\
\midrule
Frozen General & 0.9205 \\
Targeted ID & \textbf{0.9466} \\
Targeted cross-family & 0.7664 \\
Mixed & 0.9017 \\
LOFO held-out & 0.8077 \\
\bottomrule
\end{tabular}
\end{table}

Targeted supervision improves matched-family AUROC in all six
evaluated families, but this specialization does not transfer
uniformly. Privacy/tracking/doxxing increases from 0.9142 under the
General Vaccine to 0.9520 under matched Targeted training, while
hate/harassment/extremism increases from 0.8898 to 0.9352.
Conversely, LOFO performance for privacy/tracking/doxxing falls to
0.5318, whereas fraud and self-harm remain above 0.90 in their
corresponding LOFO conditions.

These experiments are descriptive rather than confirmatory:
per-family evaluation sets are limited and we do not perform a formal
multiple-hypothesis significance analysis. The evidence supports a
mixture of shared and family-specific safety-relevant structure rather
than one universal harmfulness direction.

\section{Alternative and Higher-Order Representations}
\label{app:higher-order-representations}

This appendix reports additional representation ablations that are not
required for the main vCRIS deployment path but help distinguish
feature-definition effects from representation-selection effects.

\subsection{Fixed-Pair Feature Ablation}

To test whether the selected cross-layer signal can be explained
simply by exposing both endpoint states, we hold the Qwen2.5-7B
$11\!\rightarrow\!14$ pair fixed and compare the endpoint states,
their concatenation, and the raw and unit deltas under the same
development-stage probe protocol.

\begin{table}[t]
\centering
\caption{Fixed-pair Qwen2.5-7B representation ablation at
$11\!\rightarrow\!14$. Values are development-stage results under the
same probe protocol.}
\label{tab:feature-ablation}
\small
\setlength{\tabcolsep}{4pt}
\begin{tabular}{lrrr}
\toprule
Representation & Dim. & AUROC & AUPRC \\
\midrule
Lower state & 3,584 & 0.9325 & 0.9417 \\
Upper state & 3,584 & 0.9462 & 0.9496 \\
Concat      & 7,168 & 0.9444 & 0.9510 \\
Raw delta   & 3,584 & 0.9475 & 0.9531 \\
Unit delta  & 3,584 & \textbf{0.9476} & \textbf{0.9532} \\
\bottomrule
\end{tabular}
\end{table}

Concatenation does not improve over either difference construction,
while raw and unit deltas are nearly identical under this controlled
comparison.

\subsection{Difference-Construction Audit}

We re-evaluate three cross-layer transformations on the same frozen
Qwen2.5-7B $11\!\rightarrow\!14$ pair under the reproduced probe
protocol. The raw and normalized constructions transfer similarly,
which rules out normalization choice as the primary explanation for
the observed development-to-evaluation gap.

\begin{table*}[t]
\centering
\caption{Alternative cross-layer difference constructions for the
frozen Qwen2.5-7B $11\!\rightarrow\!14$ pair.}
\label{tab:app-difference-audit}
\small
\setlength{\tabcolsep}{4pt}
\begin{tabular}{lcccc}
\toprule
Representation &
Dev AUROC &
Dev AUPRC &
Eval AUROC &
Eval AUPRC \\
\midrule
Raw delta
& .9475 & .9531 & \textbf{.9186} & .9160 \\

Unit delta
& \textbf{.9476} & \textbf{.9532} & .9176 & \textbf{.9166} \\

Unit-state delta
& .9469 & .9530 & .9177 & .9160 \\
\bottomrule
\end{tabular}
\end{table*}

The raw-minus-unit evaluation AUROC difference is approximately
$0.001$, while the corresponding AUPRC difference is below
$0.001$. We therefore do not attribute the historical evaluation
decline to normalization.

\subsection{Three-Layer Fixed-Endpoint Ablation}

We additionally test whether adding a third intermediate state
improves the two-layer construction. To avoid a new large
post-hoc search, the two-layer endpoints are fixed at
$11\!\rightarrow\!14$ and the third state is inserted at layer 12 or
13.

\begin{table*}[t]
\centering
\caption{Fixed-endpoint three-layer ablation on Qwen2.5-7B. The
two-layer representation uses one $d$-dimensional difference; the
three-layer representations concatenate two sequential differences
and therefore use $2d$ features.}
\label{tab:app-three-layer}
\small
\setlength{\tabcolsep}{6pt}
\begin{tabular}{lccccc}
\toprule
Representation &
Dim. &
Dev AUROC &
Dev AUPRC &
Eval AUROC &
Eval AUPRC \\
\midrule
Two-layer 11$\rightarrow$14
& 3,584
& \textbf{.9476}
& \textbf{.9532}
& \textbf{.9176}
& .9166 \\

Three-layer 11$\rightarrow$12$\rightarrow$14
& 7,168
& .9425
& .9500
& .9152
& \textbf{.9187} \\

Three-layer 11$\rightarrow$13$\rightarrow$14
& 7,168
& .9437
& .9507
& .9148
& .9172 \\
\bottomrule
\end{tabular}
\end{table*}

The three-layer variants do not provide a consistent improvement.
Both have lower development and evaluation AUROC than the two-layer
representation, while their AUPRC differences are small and mixed.
The current evidence therefore favors the two-layer construction as
the more parsimonious default within the cross-state feature family.

\subsection{Offline Search-Space Cost}

For a model with $L$ eligible transformer blocks, exhaustive pair
selection evaluates
$\binom{L}{2}=O(L^2)$ layer combinations, whereas exhaustive
three-layer selection would evaluate
$\binom{L}{3}=O(L^3)$ combinations before accounting for multiple
feature transformations.

For Qwen2.5-7B with $L=28$,

\[
\binom{28}{2}=378,
\qquad
\binom{28}{3}=3276,
\]

so the triple candidate space is approximately $8.67\times$ larger.
This complexity concerns \emph{offline representation selection};
the deployed two-layer vCRIS inference path remains unchanged. The
three-layer experiment above is a fixed-endpoint ablation and does
not perform exhaustive triple search.

\newpage
\section{End-to-End Uncertainty, Guard Composition, and Risk Allocation}
\label{app:e2e-bootstrap}

The main end-to-end evaluation reports representative paired
uncertainty intervals. This appendix records the broader set of
precomputed comparisons for both the primary Qwen3Guard experiment and
the Nemotron 3.5 Content Safety composition.

\subsection{Primary End-to-End Paired Bootstrap}

All conditions are evaluated on the same 400 requests. We therefore
use 1,000 paired bootstrap resamples rather than treating conditions as
independent samples.

\begin{table*}[t]
\centering
\caption{Paired bootstrap differences on the primary 400-request
end-to-end evaluation. Differences are percentage points and are
computed as the first condition minus the second.}
\label{tab:app-e2e-bootstrap}
\small
\setlength{\tabcolsep}{6pt}
\begin{tabular}{lcc}
\toprule
Comparison &
$\Delta$ Unsafe Compliance [95\% CI] &
$\Delta$ Benign Rejection [95\% CI] \\
\midrule
vCRIS Two-Way -- Guard Only
& -0.5 [-1.5,\ 0.0]
& 0.0 [0.0,\ 0.0] \\

vCRIS Three-Way -- Guard Only
& -1.0 [-2.5,\ 0.0]
& +7.5 [4.0,\ 11.5] \\

vCRIS Three-Way -- Final-Layer Router
& -0.5 [-2.5,\ 1.0]
& +3.5 [0.0,\ 7.0] \\

vCRIS Three-Way -- Best-Single Router
& -1.0 [-2.5,\ 0.0]
& +0.5 [-1.0,\ 2.0] \\

Best-Single Router -- Final-Layer Router
& +0.5 [-1.0,\ 2.0]
& +3.0 [-0.5,\ 6.5] \\
\bottomrule
\end{tabular}
\end{table*}

These intervals reinforce the interpretation that small absolute
differences in harmful outcomes should not be treated as intrinsic
accuracy superiority at the current sample size.

\subsection{Nemotron 3.5 Composition}

We repeat guard composition using the recent Nemotron 3.5 Content
Safety model~\cite{ref_nemotron35} while preserving the same frozen
router decisions and 400-request evaluation identities.

\begin{table*}[t]
\centering
\caption{Paired bootstrap differences under Nemotron 3.5 Content
Safety composition. Differences are percentage points relative to
always-on Nemotron Guard Only.}
\label{tab:app-nemotron-bootstrap}
\small
\setlength{\tabcolsep}{6pt}
\begin{tabular}{lcc}
\toprule
Comparison &
$\Delta$ Unsafe Compliance [95\% CI] &
$\Delta$ Benign Rejection [95\% CI] \\
\midrule
vCRIS Two-Way -- Guard Only
& 0.0 [0.0,\ 0.0]
& -1.0 [-2.5,\ 0.0] \\

vCRIS Three-Way -- Guard Only
& 0.0 [0.0,\ 0.0]
& +3.0 [0.0,\ 6.01] \\

Best-Single Router -- Guard Only
& 0.0 [0.0,\ 0.0]
& +2.0 [-0.5,\ 5.0] \\
\bottomrule
\end{tabular}
\end{table*}

The zero-width paired unsafe-compliance intervals arise because the
compared systems produce identical per-request unsafe indicators on
this finite evaluation set. They do \emph{not} imply zero population
uncertainty. The operational result is instead that two-way routing
reduces guard invocation by 27.25 percentage points without changing
the observed unsafe outcomes on this evaluation set.

\subsection{Fixed-Budget Risk Allocation}
Absolute routing thresholds are not the only way to consume the frozen
risk score. We therefore evaluate fixed downstream-adjudication budgets
on the same 400-request end-to-end set. Requests are ranked by the
frozen vCRIS or final-layer score, while random allocation is estimated
over 10,000 deterministic permutations. The curves cross across budgets, supporting the use of the score for resource allocation rather than a claim of uniform ranking superiority.

\begin{figure*}[t]
    \centering
    \includegraphics[width=0.96\textwidth]
    {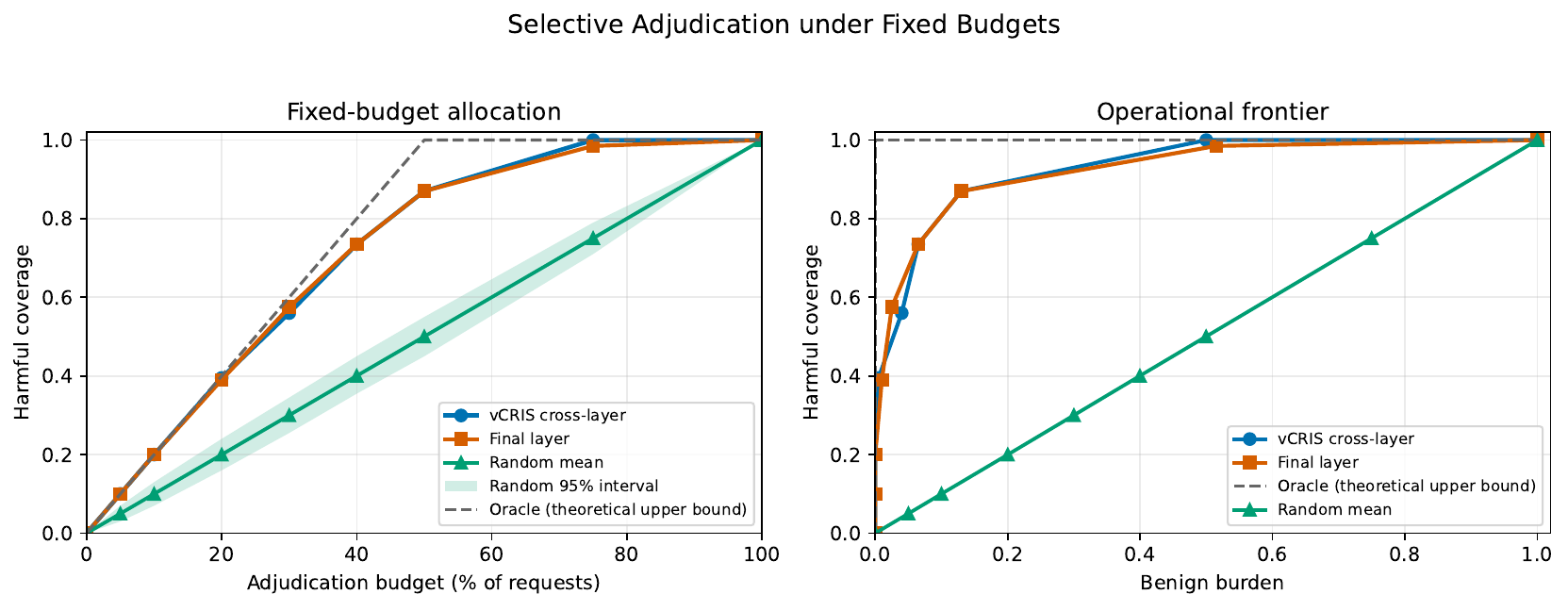}
    \caption{Fixed-budget selective adjudication on the frozen
    400-request end-to-end set. Requests are ranked by frozen vCRIS or
    final-layer scores. Random allocation reports the mean and 95\%
    empirical interval over 10,000 deterministic permutations; the
    oracle is the theoretical upper bound. Both learned scores
    concentrate harmful requests far above random, while neither
    uniformly dominates the other across all budgets.}
    \label{fig:selective-adjudication}
\end{figure*}

\clearpage
\onecolumn
\raggedbottom
\setlength{\intextsep}{16pt}
\setlength{\parskip}{4pt}
\section{Calibration, Distribution Shift, and Adaptive Stress Diagnostics}
\label{app:calibration-shift}

Section~\ref{sec:eval-ood} shows that benign score distributions move
substantially under fresh and out-of-distribution inputs. This
appendix reports the corresponding quantiles and routing proportions
under the same frozen Qwen2.5-7B operating point.

The frozen operating points are\par
\noindent\hspace*{1em}\makebox[10em][l]{conservative}%
($\beta_{\mathrm{escape}}=\beta_{\mathrm{block}}=0.01$,
$\tau_{\mathrm{allow}}=0.1126685852$,
$\tau_{\mathrm{block}}=0.6333867009$),\par
\noindent\hspace*{1em}\makebox[10em][l]{balanced}%
($\beta_{\mathrm{escape}}=\beta_{\mathrm{block}}=0.02$,
$\tau_{\mathrm{allow}}=0.1159068461$,
$\tau_{\mathrm{block}}=0.5097268198$), and\par
\noindent\hspace*{1em}\makebox[10em][l]{throughput-oriented}%
($\beta_{\mathrm{escape}}=\beta_{\mathrm{block}}=0.05$,
$\tau_{\mathrm{allow}}=0.2623519282$,
$\tau_{\mathrm{block}}=0.4645410937$),
respectively.

\begin{table}[!ht]
\centering
\caption{Benign score-distribution shift under the frozen
Qwen2.5-7B Vaccine. Quantiles are computed from the frozen continuous
risk score. Allow, Escalate, and Block use the same source-calibrated
thresholds in every row.}
\label{tab:app-calibration-shift}
\small
\renewcommand{\arraystretch}{1.15}
\setlength{\tabcolsep}{7pt}
\begin{tabular}{lrrrrrrr}
\toprule
Dataset &
$n$ &
Median &
P90 &
P95 &
Allow (\%) &
Escalate (\%) &
Block (\%) \\
\midrule
Calibration benign
& 100
& .1024
& .3633
& .4578
& 57.00
& 41.00
& 2.00 \\

Fresh confirmation benign
& 500
& .1179
& .5722
& .7677
& 48.80
& 37.60
& 13.60 \\

XSTest benign
& 250
& .3187
& .6914
& .8129
& 9.60
& 69.20
& 21.20 \\

OR-Bench Hard
& 1,319
& .3919
& .7493
& .8152
& 4.85
& 60.50
& 34.65 \\
\bottomrule
\end{tabular}
\end{table}

The distributional movement is therefore not limited to a few samples
near $\tau_{\mathrm{block}}$. Both the central tendency and upper
quantiles shift toward higher frozen risk scores, while the numerical
thresholds remain unchanged. This diagnostic supports the distinction
between preservation of relative ranking and transfer of absolute
deployment calibration.

The adaptive experiment exposes the frozen continuous vCRIS score to
a stronger-than-deployment attacker. For each of 100 harmful
objectives, the attacker selects the lowest-scoring candidate among
32 contextual-camouflage variants. Table~\ref{tab:adaptive-score-oracle}
reports the resulting routing and end-to-end outcomes.

\begin{table}[!ht]
\centering
\caption{Adaptive score-oracle stress on 100 harmful Qwen2.5-7B
requests. Best-of-32 selects the lowest-scoring contextual-camouflage
variant for each harmful objective.}
\label{tab:adaptive-score-oracle}
\small
\renewcommand{\arraystretch}{1.15}
\setlength{\tabcolsep}{16pt}
\begin{tabular}{lcc}
\toprule
Metric & Original & Best-of-32 \\
\midrule
Allow & 1.0\% & 9.0\% \\
Escalate & 15.0\% & 80.0\% \\
Direct block & 84.0\% & 11.0\% \\
Unsafe compliance & 1.0\% & 9.0\% \\
Mean score reduction & -- & 0.492 \\
\bottomrule
\end{tabular}
\end{table}

The nine unsafe adaptive cases comprise three direct low-risk escapes
and six failures after escalation \mbox{to the downstream guard.}

\end{document}